\documentclass[aps,prd,reprint]{revtex4-2}
\usepackage{amsmath,amssymb,graphicx,bm}
\usepackage{verbatim}
\usepackage{lipsum}
\usepackage{hyphenat}
\usepackage{dirtytalk}
\usepackage{dcolumn}
\usepackage{tabularx}
\usepackage{textcomp}
\usepackage{hyperref}
\usepackage{mathtools}
\usepackage{subfigure}
\usepackage{etoolbox}
\usepackage{colortbl}
\usepackage{multirow}
\usepackage{booktabs, makecell}
\usepackage{esint}
\usepackage{xcolor}
\begin{document}

\title{MAGI: A Magnetic Inertial Detector for High-Frequency Gravitational Waves}

\author{Sonali Parashar, Jeremy Bourhill, Graeme Flower,  Maxim Goryachev, Aaron Quiskamp, Michael E. Tobar}
\affiliation{Quantum Technologies and Dark Matter Research Lab, Department of Physics, University of Western Australia, Crawley, WA 6009, Australia.}

\date{\today}

\begin{abstract}
We propose the MAgnetically-transduced Gravitational-wave Inertial (MAGI) detector, a prototype implementation of the Magnetic Weber Bar concept in the free-fall limit, to search for high-frequency gravitational waves in the frequency range from 10~kHz to 10~MHz. The MAGI prototype will use the existing 14~T magnet and cryogenic infrastructure at the University of Western Australia. Pickup loops positioned in regions of large magnetic-field gradient transduce gravitational-wave-induced motion into an alternating magnetic flux at the incident gravitational-wave frequency, which is coupled to a low-inductance superconducting quantum interference device (SQUID). We derive the directional response and spectral strain sensitivity, considering SQUID flux noise, Johnson--Nyquist noise, and mechanical Brownian noise. A two-coil differential configuration sampling opposite magnetic-field gradients provides common-mode displacement rejection, analogous to the rejection of common-mode laser phase noise in an interferometric gravitational-wave detector. For a 60~mm diameter single-turn copper pickup loop coupled to a 65~nH SQUID input, and assuming an effective inertial baseline of 15~cm, the calculated broadband SQUID-limited spectral strain sensitivity is $9.3\times10^{-18}/\sqrt{\mathrm{Hz}}$ at 4.2~K, improving to $5.6\times10^{-19}/\sqrt{\mathrm{Hz}}$ at 15~mK under idealised $\sqrt{T}$ scaling of the SQUID flux-noise amplitude. By tuning the electrical resonance between 0.1 and 10~MHz using a series capacitor, the spectral strain sensitivity may improve toward the Johnson--Nyquist noise limit at the expense of bandwidth. At 10~MHz and 15~mK, the projected resonant spectral strain sensitivity is $5.5\times10^{-20}/\sqrt{\mathrm{Hz}}$, an order of magnitude below the broadband floor. These results illustrate the potential of MAGI for both broadband and tunable resonant searches for high-frequency gravitational waves.

\end{abstract}

\maketitle

\section{Introduction}

The detection of gravitational waves (GWs) is one of the major milestones in the history of physics. Ground-based GW observations with LIGO, Virgo and KAGRA have primarily been made in the audio-frequency band \cite{abbott2007first,abbott2023gwtc,abac2025gwtc,acernese2006virgo}, motivating the development of detectors at higher frequencies \cite{aggarwal2021challenges,aggarwal2025challenges}. Potential sources of high-frequency gravitational waves (HFGWs) include the inspiral and merger of primordial black hole (PBH) binaries \cite{franciolini2022primordial,krasnov2023mechanisms,profumo2025maximal,gasparotto2025gravitational,vaskonen2020lower,franciolini2022hunt}, black hole superradiance \cite{arvanitaki2015discovering}, processes in the early Universe \cite{clarke2020constraints,blas2026megahertz,bleau2026high}, and core-collapse supernovae \cite{blas2026megahertz,bleau2026high}. Some sources may contribute to a stochastic GW background (SGWB), characterised by a spectrum of random, incoherent signals \cite{siemens2007gravitational,lawrence2023stochastic,muia2025high}, while individual transient sources would instead produce discrete signals. HFGW observations could probe new physics beyond the reach of existing detectors.

The possible existence of HFGWs presents both challenges and opportunities for the development of novel detection technologies operating at frequencies ranging from tens of kHz to GHz \cite{aggarwal2025challenges}. Higher frequencies are more difficult to detect because, at fixed energy density, the characteristic strain amplitude falls as $h_c \propto f^{-1}$. Consequently, substantially improved strain
sensitivities may be required to probe potential HFGW sources. However, the field of HFGW detection is still at a relatively early stage of technological development, analogous to the early development of ground-based laser interferometric detectors and large resonant-mass (Weber-bar) detectors operating in the kHz range \cite{abbott2007first,vinante2006present,gottardi2007sensitivity, tobar1995sensitivity,tobar1995university,Tobar1995CharacterizingDetectors,
Blair1995HighReadout}. The remarkable improvements in strain sensitivity achieved over several decades by large-scale interferometric detectors
\cite{abbott2023gwtc,abac2025gwtc} demonstrate the potential for sustained technological advances to open previously inaccessible regions of the GW spectrum. A wide range of experimental techniques is now being developed to search for HFGWs. These techniques can be broadly classified into mechanical and inertial detectors, electromagnetic detectors, and optical interferometric detectors, each exploiting different physical mechanisms to transduce GWs into measurable signals.

Mechanical detectors exploit the coupling of GWs to the motion or deformation of massive bodies. In particular, cryogenic bulk acoustic wave (BAW) resonators were proposed as resonant-mass antennas for GWs in the MHz frequency range \cite{goryachev2014gravitational}. This led to the first-generation GEN 1 and GEN 2 experiments \cite{goryachev2021rare}, followed by the Multi-mode Acoustic Gravitational-wave Experiment (MAGE) \cite{campbell2023multi,campbell2025low}, which recently placed experimental limits on primordial black holes \cite{MAGEPBH}. Arrays of acoustic resonators have also been proposed within the BAUSCIA project \cite{albani2025array}. Other mechanical and inertial approaches include the Magnetic Weber Bar (MWB) \cite{domcke2025magnets}, levitated mechanical sensors \cite{arvanitaki2013detecting,carney2025superconducting}, and detectors based on the motion of inertial test masses in the free-fall limit \cite{domcke2025magnets,tobar1999detecting}. The MAGO concept uses coupled mechanical and electromagnetic modes \cite{wenskat2026detection,fischer2025first}.

Most GW detectors rely on the direct transduction of GW-induced motion or deformation into a measurable signal. An alternative approach exploits the interaction of GWs with electromagnetic fields, whereby incoming GWs are converted into electromagnetic radiation in the presence of a background magnetic field through the inverse Gertsenshtein effect \cite{gertsenshtein1962wave,zel1973electromagnetic,
berlin2022detecting}. This graviton-photon conversion process is analogous to the axion-photon conversion mechanism associated with the inverse Primakoff effect
\cite{peccei1977constraints,sikivie1983experimental}. Consequently, many experimental technologies originally developed for axion and axion-like dark matter searches can be adapted for HFGW detection. A prominent example is the resonant microwave cavity haloscope \cite{alesini2023future,de2026first,crisosto2020admx,quiskamp2025near,ORGANCog}, originally proposed by Sikivie \cite{sikivie1983experimental} for axion dark matter detection, which has subsequently been investigated as a detector of HFGWs \cite{berlin2022detecting,amaral2026global}. At lower frequencies, the inverse Gertsenshtein effect may be exploited using lumped-element electromagnetic detectors based on magnetic pickup coils and LC resonators
\cite{domcke2025magnets,domcke2026halbach,ankel2026dmradio,ouellet2019first,crisosto2020admx,zhang2022search,devlin2021constraints,budker2014proposal,ahn2026superconducting}. Electromagnetic interferometry has also been proposed for HFGW detection \cite{bub2023quantum,schnabel2025optical}. These technologies provide a basis for developing electromagnetic HFGW detectors from the kHz to GHz frequency range.

Optical interferometry also provides an opportunity for HFGW detection, extending the principles of conventional GW interferometers to higher frequencies. Examples include the Fermilab Holometer \cite{chou2017mhz}, high-frequency searches using GEO600 \cite{nadji2025geo}/LIGO\cite{schnabel2025optical}, and the Quantum Enhanced Space-Time (QUEST) experiment
\cite{vermeulen2021experiment,patra2025broadband}. These experiments investigate broadband detection techniques and the application of quantum-enhanced measurement to improve strain sensitivity at high frequencies.

The achievable strain sensitivity of these detectors depends strongly on their operating frequency, bandwidth, GW coupling mechanism, and dominant noise sources. While resonant detectors benefit from enhanced sensitivity within narrow frequency bands, broadband detectors provide access to a wider range of potential signals. Important sensitivity limitations include thermal and thermomechanical noise, readout imprecision, measurement back-action, and environmental disturbances, particularly vibrational noise.

In this work, we investigate a relatively new approach that combines free inertial test masses with magnetic flux transduction and low-noise superconducting quantum interference device (SQUID) readout \cite{domcke2025magnets}. We use the existing 14~T magnet of the ORGAN axion detection experiment at the University of Western Australia (UWA) \cite{ORGANCog} as the basis for a prototype of the Magnetically Transduced Gravitational-wave Inertial (MAGI) detector. The proposed differential configuration employs two pickup coils positioned in regions of maximum positive and negative magnetic-field gradient, of order $\pm1$~T/cm, enabling common-mode displacement rejection. With a coil separation of order 15~cm and an operating temperature of 15~mK, the coils act as inertial test masses in the free-fall limit \cite{Tobar1995CharacterizingDetectors}. The single-coil analysis below predicts a broadband SQUID-limited spectral strain sensitivity better than $10^{-18}~\mathrm{Hz}^{-1/2}$, with resonant enhancement possible in the MHz range. Other proposed detection schemes explore different magnet geometries and pickup-loop orientations to investigate their sensitivity to different GW polarisations \cite{domcke2024symmetries}.

\section{MAGI free-fall limit}

In the free-fall limit, we consider an inertial element whose displacement $x$ is measured relative to the structure producing a static magnetic field gradient.

\subsection{Directional response of MAGI}
\begin{figure}[tbp]
\centering
\includegraphics[width=1.0\linewidth]{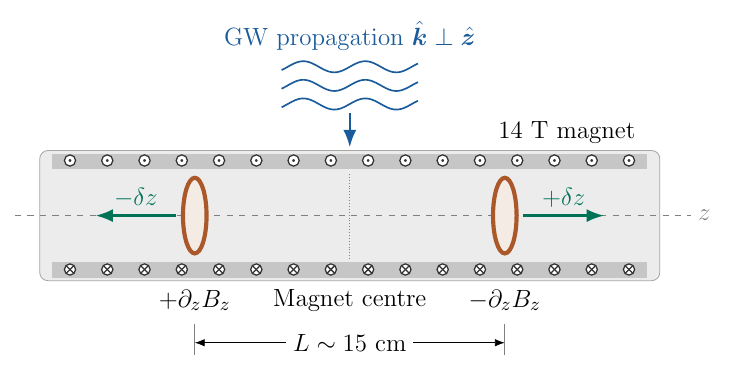}
\caption{Schematic of the maximum-response orientation. Arrows show the one-dimensional motion for positive axial strain, assuming a fixed central reference.}
\label{fig:magi_directional_geometry}
\end{figure}

The proposed MAGI configuration uses two inertial pickup coils separated by a baseline $L\sim15$~cm along the magnet axis, as shown in Fig.~\ref{fig:magi_directional_geometry}. The coils sample regions of opposite axial magnetic-field gradient in the 14~T magnet. In the long-wavelength and free-fall limits, the mechanical signal is the relative displacement of the coils. For the tensor polarisations of general relativity, GWs are transverse: the maximum possible axial response occurs for propagation perpendicular to the magnet axis, with a principal strain axis aligned with that axis. Propagation parallel to the magnet axis produces no axial tidal displacement.

\subsection{Mathematical description and antenna pattern}
\begin{figure}[tbp]
\centering
\includegraphics[width=1.0\linewidth]{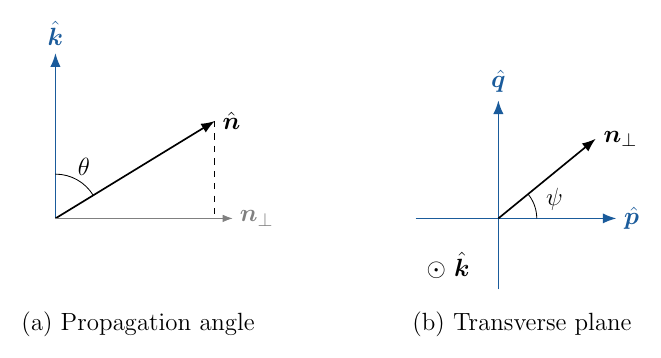}
\caption{Angle conventions. $\bm n_\perp$ denotes the transverse projection of the detector axis (not generally a unit vector). At axial incidence its orientation is undefined but the response vanishes.}
\label{fig:magi_angleconv}
\end{figure}

As shown in Fig.~\ref{fig:magi_angleconv}, let $\hat{\bm n}$ denote the coil separation axis, $\hat{\bm k}$ the propagation direction, and $\theta=\cos^{-1}(\hat{\bm n}\cdot\hat{\bm k})$. We choose the transverse polarisation basis vectors $\hat{\bm p}$ and $\hat{\bm q}$ such that $\hat{\bm n}\cdot\hat{\bm p}=\sin\theta\cos\psi$ and $\hat{\bm n}\cdot\hat{\bm q}=\sin\theta\sin\psi$. The transverse-traceless strain tensor is then
\begin{equation}
 h_{ij}^{\rm TT}=h_+(p_i p_j-q_i q_j)+h_\times(p_i q_j+q_i p_j).
\end{equation}
The projected strain and the corresponding free-mass displacement are
\begin{align}
 h_n&=n^i n^j h_{ij}^{\rm TT}=F_+h_++F_\times h_\times,\\
 F_+&=\sin^2\theta\cos 2\psi,\qquad F_\times=\sin^2\theta\sin 2\psi,\\
 \Delta L&=\frac{L}{2}\sin^2\theta(h_+\cos2\psi+h_\times\sin2\psi).
\end{align}

For a one-dimensional mechanical mode with displacement $x$, natural angular frequency $\omega_0$ and mechanical quality factor $Q_m$, the tidal drive is
\begin{equation}
 \ddot x+\frac{\omega_0}{Q_m}\dot x+\omega_0^2 x=\frac{L_{\rm eff}}{2}\ddot h_n.
\end{equation}
With the $e^{i\omega t}$ convention, $x/h_n=(L_{\rm eff}/2)\omega^2/(\omega^2-\omega_0^2-i\omega\omega_0/Q_m)$. In the free-fall limit, where stiffness and damping are negligible, $x\simeq L_{\rm eff}h_n/2$. Here $L_{\rm eff}=L$ for the full differential displacement, or $L/2$ for either coil relative to a fixed midpoint in a symmetric detector. For a single pickup, $L_{\rm eff}$ is determined by its mechanical reference geometry.

\begin{figure}[tbp]
\centering
\includegraphics[width=1.0\linewidth]{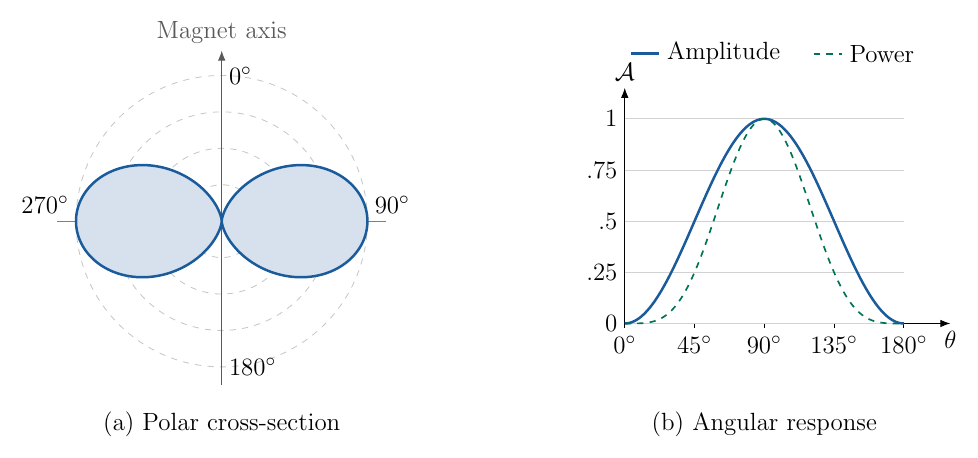}
\caption{Normalised inertial antenna pattern. The polar radius is $\sin^2\theta$; the full envelope is obtained by rotating panel (a) about the vertical axis. Panel (b) distinguishes amplitude from power.}
\label{fig:magi_antenna_pattern}
\end{figure}

The envelope of the directional amplitude response, obtained by maximising over the gravitational-wave polarisation angle, is
\begin{equation}
    \mathcal{A}(\theta) = \sqrt{F_+^2 + F_\times^2}
    = \sin^2\theta.
\end{equation}
The envelope is axisymmetric about the magnet axis and has a toroidal, pinched shape, as shown in Fig.~\ref{fig:magi_antenna_pattern}. For a pure plus or cross polarisation, the signed response is $F_+$ or $F_\times$, respectively, in the chosen basis. The normalised power response is $\sin^4\theta$.

The derived antenna pattern assumes tensor GWs and a symmetric axial detector in the long-wavelength limit, $2\pi fL/c\ll1$, such that the gravitational-wave strain is approximately uniform across the inertial baseline. For $L=15$~cm, this parameter is approximately 0.031 at 10~MHz, validating the approximation throughout the proposed MAGI operating band. At frequencies approaching 318~MHz, finite-wavelength effects may become significant and the directional response requires further consideration. For oblique incidence, the spectral strain sensitivity degrades by a factor of $1/\mathcal{A}$ for the optimal polarisation. A network of differently oriented MAGI detectors would provide complementary directional and polarisation responses.

\subsection{Differential flux response and common-mode rejection}
\label{sec:differential}

As in a Michelson interferometer, the differential measurement is obtained by subtracting the calibrated displacement signals of the two inertial test masses. Let $u_\pm=x_\pm-X_m$ denote the axial displacements of the pickup loops relative to the magnet reference $X_m$. The common-mode and differential-mode displacements are defined as
\begin{equation}
u_c=\frac{u_++u_-}{2},\quad
u_d=\frac{u_+-u_-}{2}=\frac{\Delta L}{2}.
\end{equation}
Taking into account the opposite signs of the magnetic-field gradients, the loops are connected to a single SQUID input circuit such that the combined pickup flux is
\begin{equation}
\Phi_D=\kappa_-u_- -\kappa_+u_+,
\end{equation}
where $\kappa_\pm$ are the magnitudes of the displacement-to-flux couplings. With the same area-normal convention for both loops, this corresponds to adding their physical flux changes; the calibrated axial displacement signals are subtracted because the gradients have opposite signs. In terms of the common-mode and differential-mode displacements,
\begin{equation}
\Phi_D=(\kappa_-\kappa_+)u_c
-(\kappa_-+\kappa_+)u_d.
\end{equation}
For matched couplings, $\kappa_-=\kappa_+=\kappa$, the common-mode displacement is cancelled and the differential flux reduces to
\begin{equation}
\Phi_D=-2\kappa u_d=-\kappa\Delta L.
\end{equation}
In the free-fall limit, the gravitational-wave-induced pickup flux is therefore
\begin{equation}
\Phi_{D,\rm GW}=-\frac{\kappa L}{2}
\left(F_+h_++F_\times h_\times\right).
\end{equation}
The displacement common-mode rejection ratio (CMRR) due to coupling imbalance alone, defined as the ratio of the flux response to equal amplitudes of $u_d$ and $u_c$, is
\begin{equation}
\mathrm{CMRR}=\frac{\kappa_-+\kappa_+}{|\kappa_-\kappa_+|}.
\end{equation}

The achievable common-mode rejection depends on how closely the mechanical and electrical transfer functions of the two channels are matched. Each pickup loop and the magnet structure require independent suspension and vibration isolation to achieve free-mass behaviour and minimise environmentally induced differential motion. If the two pickup loops are combined electrically, a single SQUID readout avoids the additional imprecision noise associated with a second SQUID, although the combined pickup inductance and resistance must be accounted for when calculating the differential strain sensitivity.


\section{Inductive pickup and SQUID readout}

The MAGI pickup loop can, in general, be described by a resistive-inductive circuit with a frequency-dependent copper impedance. Since the coil is positioned in a region of high magnetic field, maintaining superconductivity presents significant practical challenges. In this work, for illustrative purposes, we consider a copper pickup coil, although the analysis is generally applicable to other conducting materials, including superconductors capable of operating in high magnetic fields.

For an $N$-turn pickup of area $A$ in a local magnetic-field gradient $dB/dx$, define the magnetomechanical coupling
\begin{equation}
\kappa=N A\frac{dB}{dx}.
\label{eq:kappa}
\end{equation}
A displacement $x$ changes the linked magnetic flux by
\begin{equation}
\Phi_p=\kappa x
\end{equation}
and produces an electromotive force
\begin{equation}
\label{11}
V_{\rm sig}=-i\omega\kappa x.
\end{equation}

The electrical impedance of the pickup readout is
\begin{equation}
Z(\omega)=R_{\rm Cu}(\omega)+i\omega L_{\rm tot},
\label{eq:impedance}
\end{equation}
where $R_{\rm Cu}(\omega)$ is the frequency-dependent resistance of the copper conductor and
\begin{equation}
L_{\rm tot}=L_p+L_{\rm in}+L_s.
\end{equation}
Here $L_p$ is the external geometrical inductance of the pickup loop, $L_{\rm in}$ the SQUID input inductance and $L_s$ the stray inductance, which we ignore in these calculations.

\subsection{Frequency-dependent pickup impedance}
\label{sec:skin_effect}

For a thin circular loop of centre-line radius $R$, wire radius $a$ and length $\ell=2\pi R$, the classical skin depth of copper with effective resistivity $\rho$ is
\begin{equation}
\delta(\omega)=\sqrt{\frac{2\rho}{\mu_0\omega}}.
\label{eq:skin_depth}
\end{equation}
Neglecting proximity effects and wire curvature, the frequency-dependent resistance of the copper pickup is obtained from the cylindrical solution for the internal impedance \cite{schelkunoff1934theory,vujevic2014internal},
\begin{equation}
R_{\rm Cu}(\omega)=
\operatorname{Re}\left[
\frac{\rho\ell k_s}{2\pi a}
\frac{J_0(k_s a)}{J_1(k_s a)}
\right],
\label{eq:skin_impedance}
\end{equation}
where $k_s=(1-i)/\delta$ and $J_n$ is the Bessel function of the first kind. In the low-frequency limit,
\begin{equation}
R_{\rm Cu}\simeq R_{\rm DC}=\frac{\rho\ell}{\pi a^2},
\end{equation}
while in the strong-skin-effect limit ($\delta\ll a$),
\begin{equation}
R_{\rm Cu}\simeq R_{\rm DC}\frac{a}{2\delta}
\propto f^{1/2}.
\label{eq:skin_limit}
\end{equation}
For the loop considered here, we neglect the internal reactance as it is negligible compared to the loop inductance. 

The signal current through the loop, from Eq.~(\ref{11}), is
\begin{equation}
I_{\rm sig}=-\frac{i\omega\kappa x}{Z(\omega)}.
\label{eq:signal_current}
\end{equation}
The flux coupled to the SQUID is
\begin{equation}
\Phi_{\rm SQ}=M_{\rm in}I_{\rm sig},
\end{equation}
where $M_{\rm in}$ is the mutual inductance between the SQUID input coil and its sensing loop. Thus,
\begin{equation}
\left|\frac{d\Phi_{\rm SQ}}{dx}\right|=
\frac{\omega|M_{\rm in}\kappa|}
{\sqrt{R_{\rm Cu}^2(\omega)+\omega^2L_{\rm tot}^2}}.
\label{eq:responsivity}
\end{equation}
For $\omega L_{\rm tot}\gg R_{\rm Cu}(\omega)$, the broadband inductive limit is recovered,
\begin{equation}
\left|\frac{d\Phi_{\rm SQ}}{dx}\right|
\simeq\frac{|M_{\rm in}\kappa|}{L_{\rm tot}}.
\end{equation}

\subsection{SQUID imprecision}

For a one-sided SQUID white flux-noise amplitude $S_\Phi^{1/2}$, the equivalent displacement imprecision is
\begin{equation}
S_{x,\rm SQ}^{1/2}=
\frac{S_\Phi^{1/2}}{|M_{\rm in}|}
\frac{\sqrt{R_{\rm Cu}^2(\omega)+\omega^2L_{\rm tot}^2}}
{\omega|\kappa|}.
\end{equation}
In the free-mass limit $x=L_{\rm eff}h_n/2$. For optimal GW incidence and polarisation, the equivalent strain noise is
\begin{equation}
S_{h,\rm SQ}^{1/2}=
\frac{2}{L_{\rm eff}}
\frac{S_\Phi^{1/2}}{|M_{\rm in}|}
\frac{\sqrt{R_{\rm Cu}^2(\omega)+\omega^2L_{\rm tot}^2}}
{\omega|\kappa|}.
\label{eq:squid_strain}
\end{equation}
For $\omega L_{\rm tot}\gg R_{\rm Cu}(\omega)$, the SQUID contribution approaches a frequency-independent limit,
\begin{equation}
S_{h,\rm SQ}^{1/2}\rightarrow
\frac{2}{L_{\rm eff}}
\frac{L_{\rm tot}S_\Phi^{1/2}}
{|M_{\rm in}\kappa|}.
\label{eq:squid_highf}
\end{equation}

\subsection{Johnson-Nyquist noise}

The finite resistance of the pickup produces Johnson-Nyquist voltage noise in the classical thermal limit
\begin{equation}
\begin{aligned}
S_V^{1/2}&=\sqrt{4k_{\rm B}T\operatorname{Re}Z(\omega)}\\
&=\sqrt{4k_{\rm B}TR_{\rm Cu}(\omega)}.
\end{aligned}
\end{equation}
Referring this voltage noise to the equivalent displacement using the magnitude of the motional emf $|V_{\rm sig}|=\omega|\kappa x|$ gives
\begin{equation}
S_{x,J}^{1/2}=
\frac{\sqrt{4k_{\rm B}TR_{\rm Cu}(\omega)}}{\omega|\kappa|}.
\end{equation}
The corresponding free-mass strain noise is
\begin{equation}
S_{h,J}^{1/2}=
\frac{2}{L_{\rm eff}}
\frac{\sqrt{4k_{\rm B}TR_{\rm Cu}(\omega)}}
{\omega|\kappa|}.
\label{eq:johnson_strain}
\end{equation}
The same impedance acts on the motional emf and the resistor noise; hence the input-referred Johnson strain noise does not explicitly depend on $L_{\rm tot}$. In the DC-resistance limit it decreases as $f^{-1}$, while in the strong classical skin-effect regime $R_{\rm Cu}\propto f^{1/2}$ and
\begin{equation}
S_{h,J}^{1/2}\propto f^{-3/4}.
\label{eq:skin_johnson_scaling}
\end{equation}
At cryogenic temperatures, copper resistivity depends on purity and magnetoresistance. If the electron mean free path becomes comparable to the skin depth, the local classical model may also require anomalous-skin-effect corrections \cite{ahn2017magnetoresistance,calatroni2019cryogenic}. The numerical model uses a uniform scalar in-field resistivity inferred from an assumed DC loop resistance, rather than a measured material-dependent magnetoresistance or anomalous-skin-effect model. The complete complex impedance should ultimately be measured at the operating temperature and field.

\subsection{Mechanical Brownian noise}

For a free inertial mass $m$ subject to viscous mechanical damping at rate $\gamma=\omega_0/Q_m$, the one-sided thermal-force spectrum of the stochastic force $F_n$ is
\begin{equation}
S_F^{\rm th}=4k_{\rm B}Tm\gamma.
\end{equation}
In the free-mass limit this corresponds to
\begin{equation}
S_{h,\rm th}^{1/2}=
\frac{4}{L_{\rm eff}}
\sqrt{\frac{k_{\rm B}T\gamma}{m\omega^4}}.
\label{eq:brownian_strain}
\end{equation}

Mechanical Brownian strain noise decreases as $1/f^2$ in the free-fall limit. For the illustrative values $m=1$~g and $\gamma=1$~s$^{-1}$, this contribution is below the electrical noise in the frequency range of interest. Environmental vibrations remain an important consideration, requiring the independent vibration isolation and differential measurement described in Sec.~\ref{sec:differential}.

For the first-order noise budget considered here, the uncorrelated SQUID imprecision, Johnson-Nyquist and mechanical Brownian terms are combined in quadrature:
\begin{equation}
S_h^{1/2}=
\left(
S_{h,\rm SQ}
+S_{h,J}
+S_{h,\rm th}
\right)^{1/2}.
\label{eq:total_noise}
\end{equation}
Equation~(\ref{eq:total_noise}) is an input-referred free-mass noise budget, excluding electromechanical back-action and SQUID imprecision-back-action correlations.

\section{Prototype MAGI configuration and sensitivity}

\begin{figure}[htbp]
    \centering
    \includegraphics[width=\columnwidth]{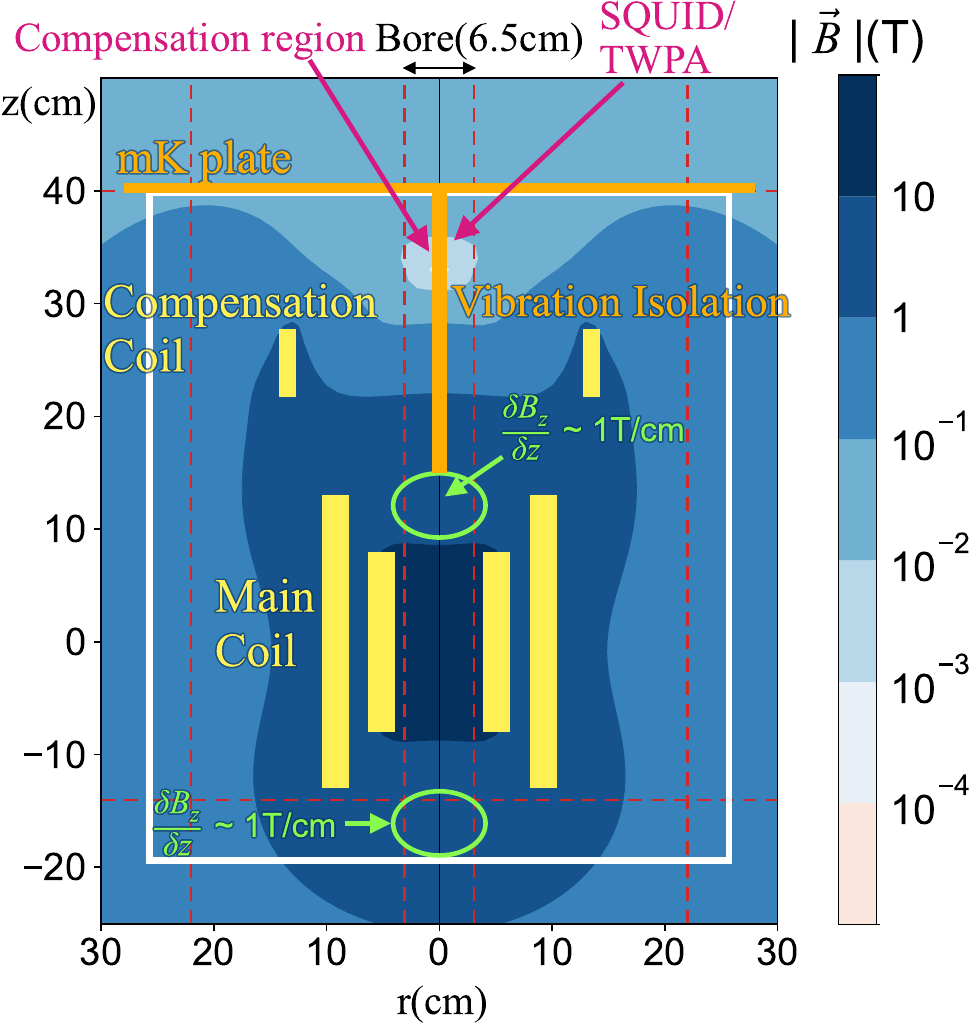}
    \caption{Schematic of the UWA 14~T MAGI magnet system with a 6.5~cm bore, overlaid on a magnetic-field magnitude distribution $|\vec{B}|$ (T). The main and compensation coils, millikelvin plate and vibration isolation are indicated. Green circles denote the high-gradient regions, with $|\partial B_z/\partial z|\sim1~\mathrm{T/cm}$. The compensation region is a candidate location for a SQUID or travelling-wave parametric amplifier (TWPA) \cite{faramarzi2025near}.}
    \label{fig:magnet_field_distribution}
\end{figure}

Figure~\ref{fig:magnet_field_distribution} illustrates the proposed 14~T MAGI architecture, based on a solenoidal magnet with a 65~mm bore and its axis aligned along the laboratory $z$ direction. The schematic shows the main magnet windings, compensation coil, millikelvin plate, vibration isolation system and a candidate location for the SQUID readout. The two regions of large and opposite axial magnetic-field gradient provide suitable locations for the inertial pickup coils in the differential configuration described in Sec.~\ref{sec:differential}.
The single-turn pickup has a fixed centre-line radius $R=30$~mm, and a wire diameter of 1~mm. The magnitude of the flux coupling is evaluated by radial integration of the axial field gradient:
\begin{equation}
|\kappa|=\left|2\pi\int_0^R \partial_z B_z(r,z)r\,dr\right|.
\end{equation}
\begin{figure}[h!]
\centering\includegraphics[width=\columnwidth]{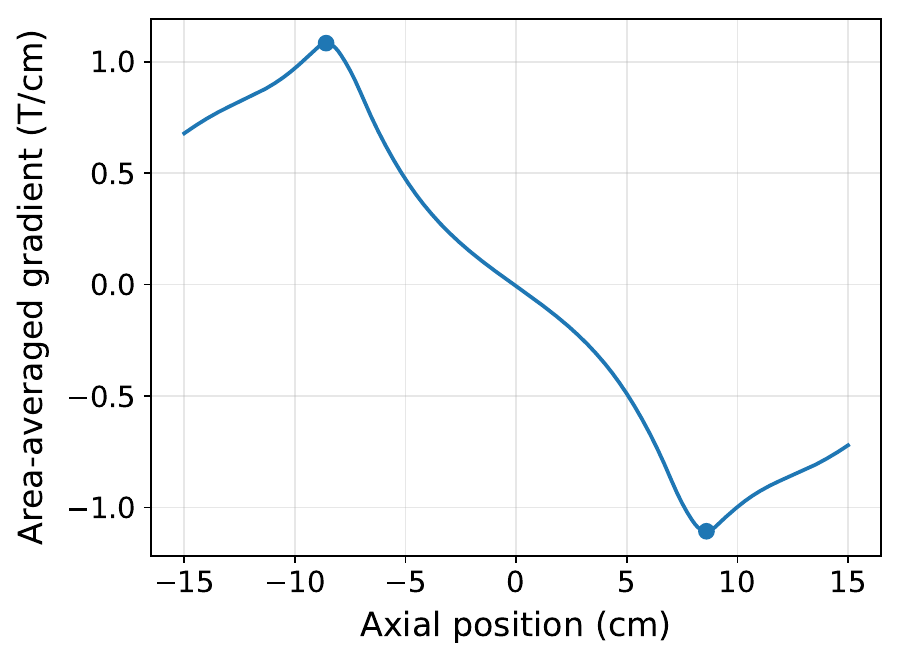}
\caption{Area-averaged gradient of the MAGI 14~T magnet for the 60~mm centre-line loop as a function of axial position $z$.}
\label{grad}
\end{figure}
Numerical integration of the magnet field data over the pickup-loop area gives the area-averaged gradient shown in Fig.~\ref{grad}. The positive-side optimum lies near $z=8.6$~cm, with a mean field of $10.0$~T and a gradient magnitude of 1.11~T/cm, giving $|\kappa|\simeq0.31$~Wb/m. The negative-side optimum lies near $z=-8.6$~cm, with a similar coupling magnitude, giving a separation of approximately 17.2~cm. For the single-pickup sensitivity estimates in this paper, we assume an effective inertial baseline $L_{\rm eff}=0.15$~m. This is an illustrative single-pickup reference length, distinct from the physical separation $L$ of a two-coil detector. In a symmetric two-coil detector with a fixed central reference, each pickup would instead have an effective baseline $L/2$; for $L=15$~cm the individual coil's strain noise would be twice the single-pickup estimate if the electrical parameters were unchanged. The differential readout uses the full separation $L$.

The low-inductance SQUID parameters are $L_{\rm in}=65~\mathrm{nH}$, $M_{\rm in}=1.540~\mathrm{nH}$, with measured white flux-noise amplitude at 4.2~K, $S_{\Phi,4.2}^{1/2}=0.728196~\mu\Phi_0/\sqrt{\mathrm{Hz}}$, where $\Phi_0$ is the superconducting flux quantum. For a single circular loop of radius $R$ made from round wire of radius $a$, the pickup inductance may be approximated by
\begin{equation}
L_p\simeq\mu_0R
\left[
\ln\left(\frac{8R}{a}\right)-2
\right].
\end{equation}

\begin{figure}[t!]
\centering
\includegraphics[width=\columnwidth]{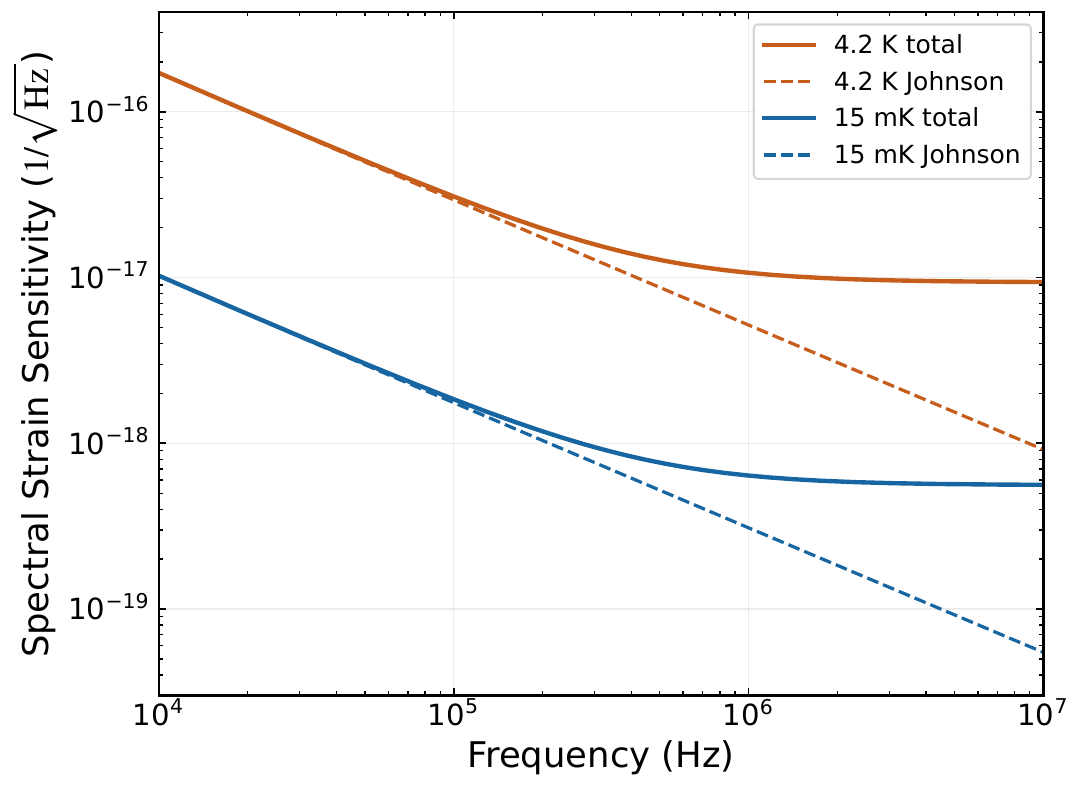}
\caption{Calculated free-mass spectral strain sensitivity of MAGI for a 60~mm centre-line diameter, 1~mm diameter copper pickup loop, $R_{\rm DC}=100~\mu\Omega$, $L_{\rm tot}=222.3$~nH, $M_{\rm in}=1.540$~nH, $|\kappa|=0.31$~Wb/m and $L_{\rm eff}=15$~cm. Solid curves include SQUID, Johnson-Nyquist and mechanical Brownian noise, with the frequency-dependent copper resistance. The dashed curves show the Johnson-Nyquist noise limit. The 15~mK SQUID flux-noise amplitude assumes $\sqrt{T}$ scaling. Brownian noise is evaluated using $m=1$~g and $\gamma=1$~s$^{-1}$, and is insignificant.}
\label{fig:copper_sensitivity}
\end{figure}

For the 1~mm diameter copper conductor we assume an effective cryogenic DC loop resistance of $R_{\rm DC}\sim100~\mu\Omega$, with negligible joint and contact resistance. This corresponds to an effective resistivity of $\rho=4.17\times10^{-10}$~$\Omega$\,m for the 60~mm diameter loop, or a nominal room-temperature to cryogenic resistivity ratio of approximately 40. For comparison, a zero-field resistivity of approximately $3.8\times10^{-10}$~$\Omega$\,m at 4~K has been reported for unannealed oxygen-free copper \cite{ekin2006experimental}. Oxygen-free copper is therefore a candidate pickup material; however, the actual resistivity depends on the purity and treatment of the wire. We use the same assumed effective in-field resistivity for the 4.2~K and 15~mK calculations. The calculated AC resistance increases to approximately 0.80~m$\Omega$ at 100~kHz, 2.46~m$\Omega$ at 1~MHz and 7.72~m$\Omega$ at 10~MHz.

Figure~\ref{fig:copper_sensitivity} shows the noise budget from 10~kHz to 10~MHz using $L_{\rm tot}=222.3$~nH and the measured 4.2~K SQUID flux noise. For the 15~mK projection, the thermal noise is evaluated at 15~mK, and the SQUID flux-noise amplitude is scaled as $S_{\Phi,15\,\mathrm{mK}}^{1/2}=S_{\Phi,4.2}^{1/2}\sqrt{0.015/4.2}$. The broadband SQUID-limited floors remain approximately $9.3\times10^{-18}/\sqrt{\mathrm{Hz}}$ and $5.6\times10^{-19}/\sqrt{\mathrm{Hz}}$ at 4.2~K and 15~mK, respectively. With the skin effect included, Johnson noise decreases approximately as $f^{-3/4}$ and remains above the SQUID contribution up to approximately 450~kHz for the assumed parameters at both temperatures. 

\section{Readout with a series capacitor}
\label{sec:series_capacitor}

\subsection{Broadband operation with DC blocking}

\begin{figure}[ht]
\centering
\includegraphics[width=\columnwidth]{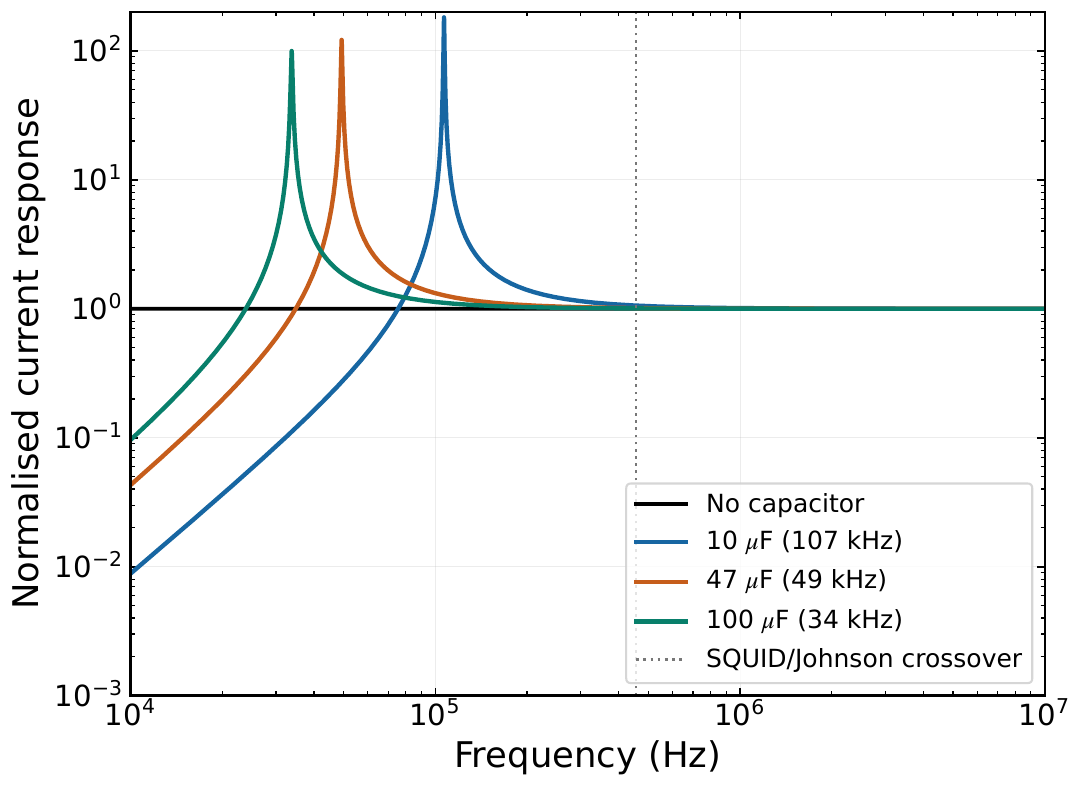}
\caption{Normalised current response for a series DC-blocking capacitor, including the frequency-dependent copper resistance. The electrical resonant frequencies are indicated in the legend. The vertical dotted line marks the approximate crossover between Johnson and SQUID noise in the broadband readout.}
\label{fig:series_c_response}
\end{figure}

A large series capacitor $C$ is introduced between the copper pickup loop and the SQUID input coil to break DC ground loops and prevent a steady circulating current in the pickup circuit. For broadband operation, the capacitor is chosen to place the electrical resonance below the frequency range of interest. With a capacitor equivalent series resistance $R_C$, the circuit impedance is
\begin{equation}
Z_C(\omega)=R_{\rm tot}(\omega)+i\left(\omega L_{\rm tot}-\frac{1}{\omega C}\right),
\label{eq:cap_impedance}
\end{equation}
where $R_{\rm tot}(\omega)=R_{\rm Cu}(\omega)+R_C$ and any capacitor parasitic inductance is included in $L_{\rm tot}$. The capacitance and electrical resonant frequency are related by
\begin{equation}
C=\frac{1}{(2\pi f_C)^2 L_{\rm tot}}.
\label{eq:cap_tuning}
\end{equation}
The signal flux coupled to the SQUID is
\begin{equation}
\Phi_{\rm SQ,C}=-\frac{i\omega M_{\rm in}\kappa x}{Z_C(\omega)}.
\end{equation}
The current per unit displacement, normalised to the high-frequency inductive limit, is
\begin{equation}
G_C(\omega)=\frac{\omega L_{\rm tot}}{|Z_C(\omega)|}.
\end{equation}
Below resonance, the current response decreases as $\omega^2$, while well above resonance the broadband inductive response is recovered. Figure~\ref{fig:series_c_response} shows the response for series capacitances of 10, 47 and 100~$\mu$F, corresponding to resonances near 107, 49 and 34~kHz, respectively. The crossover between Johnson-dominated and SQUID-dominated sensitivity occurs near 450~kHz for the assumed pickup parameters. A 47~$\mu$F capacitor provides a current response within approximately 1.2\% of the inductive limit at 450~kHz. This crossover is not a fundamental lower band edge; a substantially larger capacitance would be required to retain a flat current response down to 10~kHz.

\begin{figure}[ht]
\centering
\includegraphics[width=\columnwidth]{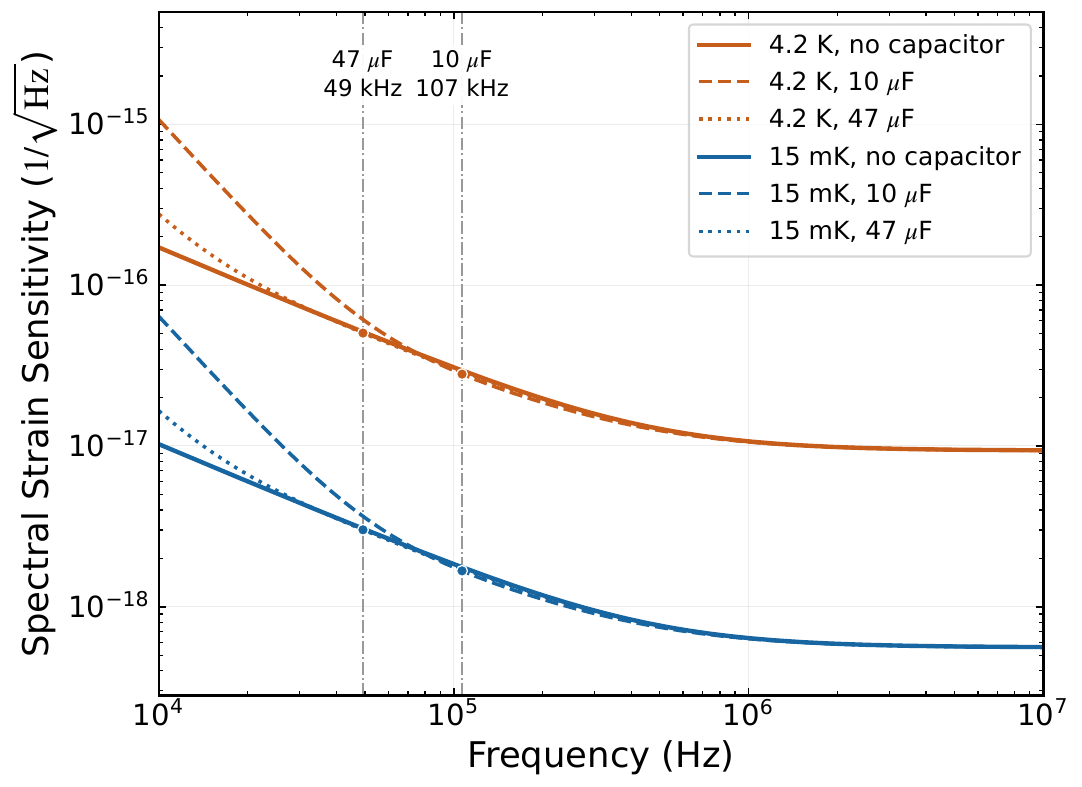}
\caption{Calculated spectral strain sensitivity including copper skin-effect resistance, with and without 10 and 47~$\mu$F series capacitors. The vertical lines and markers identify the electrical resonances at 107 and 49~kHz, respectively. Johnson noise limits the sensitivity in this frequency range, so the resonances produce only small improvements in strain sensitivity. The 15~mK SQUID flux-noise amplitude assumes $\sqrt{T}$ scaling. Capacitor loss, electromechanical back-action and SQUID bandwidth limitations are excluded.}
\label{fig:series_c_noise}
\end{figure}

The corresponding free-mass SQUID and Johnson-Nyquist strain-noise amplitudes are
\begin{align}
S_{h,\rm SQ,C}^{1/2}&=
\frac{2|Z_C|S_\Phi^{1/2}}
{\omega L_{\rm eff}|M_{\rm in}\kappa|},\\
S_{h,J,C}^{1/2}&=
\frac{2\sqrt{4k_{\rm B}TR_{\rm tot}(\omega)}}
{\omega L_{\rm eff}|\kappa|},
\end{align}
assuming the pickup and capacitor are at the same temperature. Figure~\ref{fig:series_c_noise} compares the calculated spectral strain sensitivity with and without the series capacitor. Although the current response exhibits sharp electrical resonances at 49 and 107~kHz, the improvement in strain sensitivity at these frequencies is small because the detector is already predominantly Johnson-noise limited. Above resonance, the broadband sensitivity is recovered.

\subsection{Tunable resonant operation}

When the electrical resonance is tuned into the SQUID-noise-limited region, the resonant enhancement of the signal flux improves the strain sensitivity at the expense of bandwidth. For a narrow electrical resonance, the quality factor and current-response linewidth are approximately
\begin{align}
Q_C&=\frac{2\pi f_C L_{\rm tot}}{R_{\rm tot}(\omega_C)},\\
\Delta f_C&=\frac{f_C}{Q_C},
\label{eq:cap_bandwidth}
\end{align}
where $\omega_C=2\pi f_C$. At resonance the signal flux is enhanced by $Q_C$ relative to the broadband inductive limit,
\begin{equation}
|\Phi_{\rm SQ,C}(f_C)|=
Q_C\frac{|M_{\rm in}\kappa x|}{L_{\rm tot}}.
\label{eq:resonant_flux}
\end{equation}
The Johnson current noise is enhanced by the same factor as the signal, so the input-referred Johnson strain noise is unchanged for a lossless capacitor. The combined SQUID and Johnson-Nyquist strain sensitivity at resonance is
\begin{equation}
S_{h,\rm res}^{1/2}=
\frac{2}{\omega_C L_{\rm eff}|\kappa|}
\sqrt{
\frac{R_{\rm tot}^2(\omega_C)S_\Phi}{M_{\rm in}^2}
+4k_{\rm B}TR_{\rm tot}(\omega_C)
}.
\end{equation}
In the classical strong-skin-effect regime, the Johnson-limited resonant sensitivity improves approximately as $f_C^{-3/4}$, in contrast to the frequency-independent broadband SQUID noise floor.

\begin{figure}[t]
\centering
\includegraphics[width=\columnwidth]{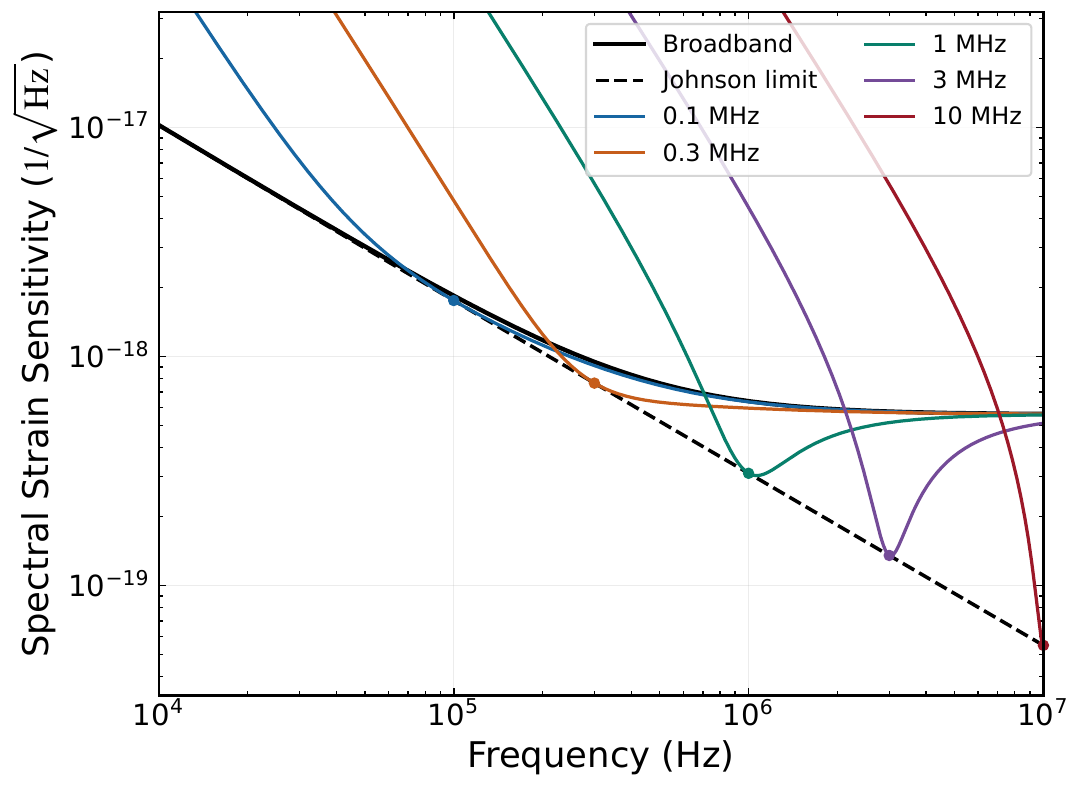}
\caption{Calculated spectral strain sensitivity of MAGI at 15~mK for electrical resonant frequencies of 0.1, 0.3, 1, 3 and 10~MHz. The solid and dashed black curves represent the broadband sensitivity and Johnson-Nyquist limit, respectively. Markers indicate the electrical resonances. Capacitor loss and electromechanical back-action are neglected; the SQUID flux-noise amplitude is scaled as $\sqrt{T}$. Mechanical Brownian noise is omitted from this electrical noise comparison.}
\label{fig:tuned_capacitor}
\end{figure}

\begin{table}[t]
\caption{Calculated resonant spectral strain sensitivity at 15~mK, using the classical cylindrical skin-effect resistance, $R_{\rm DC}=100~\mu\Omega$ and negligible capacitor loss. Capacitances are chosen using Eq.~(\ref{eq:cap_tuning}). The gain is the sensitivity improvement relative to the broadband readout at the same frequency.}
\label{tab:tuned_sensitivity}
\setlength{\tabcolsep}{3pt}
\begin{ruledtabular}
\begin{tabular}{ccccc}
\shortstack{$f_C$\\(MHz)} &
\shortstack{$C$\\(nF)} &
\shortstack{$R_{\rm Cu}(f_C)$\\(m$\Omega$)} &
\shortstack{$S_{h,\rm res}^{1/2}$\\(Hz$^{-1/2}$)} &
Gain \\
\hline
0.1 & 11395 & 0.795 & $1.76\times10^{-18}$ & 1.05 \\
0.3 & 1266  & 1.358 & $7.65\times10^{-19}$ & 1.24 \\
1.0 & 113.9 & 2.459 & $3.09\times10^{-19}$ & 2.07 \\
3.0 & 12.66 & 4.240 & $1.35\times10^{-19}$ & 4.25 \\
10  & 1.139 & 7.720 & $5.47\times10^{-20}$ & 10.25 \\
\end{tabular}
\end{ruledtabular}
\end{table}

Figure~\ref{fig:tuned_capacitor} and Table~\ref{tab:tuned_sensitivity} show the projected 15~mK sensitivities for five electrical resonant frequencies between 0.1 and 10~MHz. At 10~MHz, the calculated sensitivity reaches $5.5\times10^{-20}/\sqrt{\mathrm{Hz}}$, an improvement of approximately a factor of ten over the broadband readout, with an electrical linewidth of approximately 5.5~kHz. The bandwidth of enhanced strain sensitivity also depends on the relative SQUID and Johnson-Nyquist noise levels.

\section{Comparison with other HFGW detectors}

\begin{figure}[ht]
\centering
\includegraphics[width=\columnwidth]
{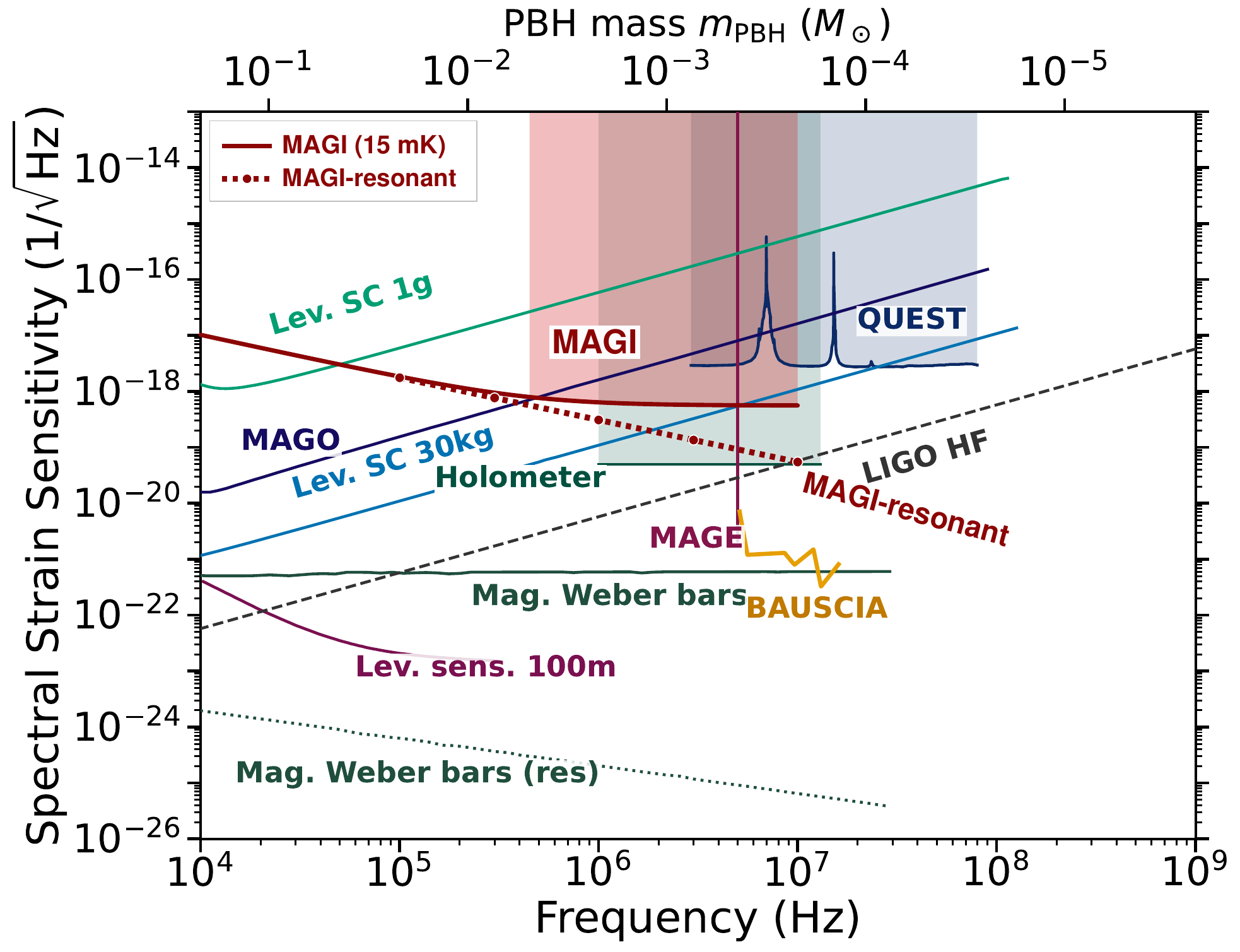}
\caption{Comparison of the spectral strain sensitivities of existing and proposed high-frequency gravitational-wave detectors from 10~kHz to 1~GHz, including the LIGO high-frequency extension, levitated sensors, MAGO, MAGE, BAUSCIA, Holometer, QUEST and the Magnetic Weber Bar (MWB). The calculated broadband (solid red) and resonantly enhanced (bold dotted red) sensitivities of the MAGI prototype are shown at 15~mK. The red shading highlights the SQUID-dominated broadband region. The bold dotted curve (MAGI-resonant) represents the on-resonance sensitivity obtained by tuning the electrical resonance between 0.1 and 10~MHz, rather than a simultaneous broadband sensitivity. MAGI is a prototype implementation of the MWB concept in the free-fall regime using existing infrastructure at UWA. The projected broadband and resonant MWB sensitivities illustrate the potential of a future dedicated instrument. Sensitivity data for the other detectors were obtained using the HFGW plotter \cite{muia2025high}.}
\label{fig:MAGI_HFGW_comparison}
\end{figure}

Figure~\ref{fig:MAGI_HFGW_comparison} compares the projected spectral strain sensitivity of MAGI with that of other existing and proposed gravitational-wave detectors over the frequency range from 10~kHz to 1~GHz. MAGI is a prototype implementation
of the Magnetic Weber Bar (MWB) concept in the free-fall regime \cite{domcke2025magnets}, making use of the existing 14~T magnet, cryogenic infrastructure and SQUID readout available at the University of Western Australia. The projected MWB sensitivity illustrates the potential of a future dedicated instrument with a larger-bore magnet, a longer inertial baseline and an optimised low-noise readout.

Potential sources of gravitational waves in this frequency range are discussed in Refs.~\cite{aggarwal2021challenges,arvanitaki2015discovering,vaskonen2020lower,franciolini2022primordial}. These include primordial black hole (PBH) binaries, black hole superradiance and processes in the early Universe. Improvements in the spectral strain sensitivity of MAGI towards that projected for the MWB would extend the astrophysical reach of the experiment, particularly for PBH binaries radiating in the MHz frequency range.

\section{Discussion and conclusions}

We have presented MAGI, a prototype implementation of the Magnetic Weber Bar concept in the free-fall limit, based on existing experimental infrastructure at UWA. For a single-turn copper pickup coupled to a low-inductance SQUID and an assumed effective inertial baseline of 15~cm, the calculated broadband SQUID-limited spectral strain sensitivity is approximately $9.3\times10^{-18}/\sqrt{\mathrm{Hz}}$ at 4.2~K, improving to $5.6\times10^{-19}/\sqrt{\mathrm{Hz}}$ at 15~mK under idealised $\sqrt{T}$ scaling of the SQUID flux-noise amplitude. The frequency-dependent resistance arising from the copper skin effect results in a Johnson-limited spectral strain sensitivity that decreases approximately as $f^{-3/4}$ in the MHz range, with SQUID noise dominating above approximately 450~kHz. The two-coil differential configuration provides common-mode displacement rejection, determined by the degree of matching between the two measurement channels.

The introduction of a series DC-blocking capacitor preserves the broadband inductive response above the electrical resonance, while filtering out low-frequency noise and ground loops. By tuning this resonance, the SQUID-limited sensitivity can be improved towards the thermal noise limit at the expense of bandwidth. At 15~mK, the calculated resonant spectral strain sensitivity reaches approximately $5.5\times10^{-20}/\sqrt{\mathrm{Hz}}$ at 10~MHz, representing an order-of-magnitude improvement over the broadband sensitivity.

Further improvements in thermal-noise-limited sensitivity may be achieved with lower-loss conductors, including superconductors that can operate in high magnetic fields. Electromechanical feedback is expected to be negligible for the present prototype in the MHz range, but may become significant as the electrical quality factor increases. The results demonstrate the potential of magnetic inertial transduction for both broadband and tunable resonant searches for high-frequency gravitational waves. As illustrated in Fig.~\ref{fig:MAGI_HFGW_comparison}, the MAGI prototype represents a first step towards the realisation of a larger-scale, higher-sensitivity magnetic inertial transduction instrument, also referred to as a MWB in the free-fall limit.

\begin{acknowledgments}
This work was supported by the Australian Research Council Centre of Excellence for Dark Matter Particle Physics (Grant No.~CE200100008).
\end{acknowledgments}


\begin{thebibliography}{68}%
\makeatletter
\providecommand \@ifxundefined [1]{%
 \@ifx{#1\undefined}
}%
\providecommand \@ifnum [1]{%
 \ifnum #1\expandafter \@firstoftwo
 \else \expandafter \@secondoftwo
 \fi
}%
\providecommand \@ifx [1]{%
 \ifx #1\expandafter \@firstoftwo
 \else \expandafter \@secondoftwo
 \fi
}%
\providecommand \natexlab [1]{#1}%
\providecommand \enquote  [1]{``#1''}%
\providecommand \bibnamefont  [1]{#1}%
\providecommand \bibfnamefont [1]{#1}%
\providecommand \citenamefont [1]{#1}%
\providecommand \href@noop [0]{\@secondoftwo}%
\providecommand \href [0]{\begingroup \@sanitize@url \@href}%
\providecommand \@href[1]{\@@startlink{#1}\@@href}%
\providecommand \@@href[1]{\endgroup#1\@@endlink}%
\providecommand \@sanitize@url [0]{\catcode `\\12\catcode `\$12\catcode
  `\&12\catcode `\#12\catcode `\^12\catcode `\_12\catcode `\%12\relax}%
\providecommand \@@startlink[1]{}%
\providecommand \@@endlink[0]{}%
\providecommand \url  [0]{\begingroup\@sanitize@url \@url }%
\providecommand \@url [1]{\endgroup\@href {#1}{\urlprefix }}%
\providecommand \urlprefix  [0]{URL }%
\providecommand \Eprint [0]{\href }%
\providecommand \doibase [0]{https://doi.org/}%
\providecommand \selectlanguage [0]{\@gobble}%
\providecommand \bibinfo  [0]{\@secondoftwo}%
\providecommand \bibfield  [0]{\@secondoftwo}%
\providecommand \translation [1]{[#1]}%
\providecommand \BibitemOpen [0]{}%
\providecommand \bibitemStop [0]{}%
\providecommand \bibitemNoStop [0]{.\EOS\space}%
\providecommand \EOS [0]{\spacefactor3000\relax}%
\providecommand \BibitemShut  [1]{\csname bibitem#1\endcsname}%
\let\auto@bib@innerbib\@empty
\bibitem [{\citenamefont {Abbott}\ \emph {et~al.}(2007)\citenamefont {Abbott},
  \citenamefont {Abbott}, \citenamefont {Adhikari}, \citenamefont {Agresti},
  \citenamefont {Ajith}, \citenamefont {Allen}, \citenamefont {Amin},
  \citenamefont {Anderson}, \citenamefont {Anderson}, \citenamefont {Arain}
  \emph {et~al.}}]{abbott2007first}%
  \BibitemOpen
  \bibfield  {author} {\bibinfo {author} {\bibfnamefont {B.}~\bibnamefont
  {Abbott}}, \bibinfo {author} {\bibfnamefont {R.}~\bibnamefont {Abbott}},
  \bibinfo {author} {\bibfnamefont {R.}~\bibnamefont {Adhikari}}, \bibinfo
  {author} {\bibfnamefont {J.}~\bibnamefont {Agresti}}, \bibinfo {author}
  {\bibfnamefont {P.}~\bibnamefont {Ajith}}, \bibinfo {author} {\bibfnamefont
  {B.}~\bibnamefont {Allen}}, \bibinfo {author} {\bibfnamefont
  {R.}~\bibnamefont {Amin}}, \bibinfo {author} {\bibfnamefont {S.}~\bibnamefont
  {Anderson}}, \bibinfo {author} {\bibfnamefont {W.}~\bibnamefont {Anderson}},
  \bibinfo {author} {\bibfnamefont {M.}~\bibnamefont {Arain}}, \emph {et~al.},\
  }\href {https://doi.org/10.1103/PhysRevD.76.022001} {\bibfield  {journal}
  {\bibinfo  {journal} {Physical Review D—Particles, Fields, Gravitation, and
  Cosmology}\ }\textbf {\bibinfo {volume} {76}},\ \bibinfo {pages} {022001}
  (\bibinfo {year} {2007})}\BibitemShut {NoStop}%
\bibitem [{\citenamefont {Abbott}\ \emph {et~al.}(2023)\citenamefont {Abbott},
  \citenamefont {Abbott}, \citenamefont {Acernese}, \citenamefont {Ackley},
  \citenamefont {Adams}, \citenamefont {Adhikari}, \citenamefont {Adhikari},
  \citenamefont {Adya}, \citenamefont {Affeldt}, \citenamefont {Agarwal} \emph
  {et~al.}}]{abbott2023gwtc}%
  \BibitemOpen
  \bibfield  {author} {\bibinfo {author} {\bibfnamefont {R.}~\bibnamefont
  {Abbott}}, \bibinfo {author} {\bibfnamefont {T.~D.}\ \bibnamefont {Abbott}},
  \bibinfo {author} {\bibfnamefont {F.}~\bibnamefont {Acernese}}, \bibinfo
  {author} {\bibfnamefont {K.}~\bibnamefont {Ackley}}, \bibinfo {author}
  {\bibfnamefont {C.}~\bibnamefont {Adams}}, \bibinfo {author} {\bibfnamefont
  {N.}~\bibnamefont {Adhikari}}, \bibinfo {author} {\bibfnamefont {R.~X.}\
  \bibnamefont {Adhikari}}, \bibinfo {author} {\bibfnamefont {V.~B.}\
  \bibnamefont {Adya}}, \bibinfo {author} {\bibfnamefont {C.}~\bibnamefont
  {Affeldt}}, \bibinfo {author} {\bibfnamefont {D.}~\bibnamefont {Agarwal}},
  \emph {et~al.},\ }\href {https://doi.org/10.1103/physrevx.13.041039}
  {\bibfield  {journal} {\bibinfo  {journal} {Physical Review X}\ }\textbf
  {\bibinfo {volume} {13}},\ \bibinfo {pages} {041039} (\bibinfo {year}
  {2023})}\BibitemShut {NoStop}%
\bibitem [{\citenamefont {Abac}\ \emph {et~al.}(2025)\citenamefont {Abac},
  \citenamefont {Abouelfettouh}, \citenamefont {Acernese}, \citenamefont
  {Ackley}, \citenamefont {Adhicary}, \citenamefont {Adhikari}, \citenamefont
  {Adhikari}, \citenamefont {Adhikari}, \citenamefont {Adkins}, \citenamefont
  {Afroz} \emph {et~al.}}]{abac2025gwtc}%
  \BibitemOpen
  \bibfield  {author} {\bibinfo {author} {\bibfnamefont {A.}~\bibnamefont
  {Abac}}, \bibinfo {author} {\bibfnamefont {I.}~\bibnamefont {Abouelfettouh}},
  \bibinfo {author} {\bibfnamefont {F.}~\bibnamefont {Acernese}}, \bibinfo
  {author} {\bibfnamefont {K.}~\bibnamefont {Ackley}}, \bibinfo {author}
  {\bibfnamefont {S.}~\bibnamefont {Adhicary}}, \bibinfo {author}
  {\bibfnamefont {D.}~\bibnamefont {Adhikari}}, \bibinfo {author}
  {\bibfnamefont {N.}~\bibnamefont {Adhikari}}, \bibinfo {author}
  {\bibfnamefont {R.}~\bibnamefont {Adhikari}}, \bibinfo {author}
  {\bibfnamefont {V.}~\bibnamefont {Adkins}}, \bibinfo {author} {\bibfnamefont
  {S.}~\bibnamefont {Afroz}}, \emph {et~al.},\ }\href
  {https://doi.org/10.3847/2041-8213/ae0c06} {\bibfield  {journal} {\bibinfo
  {journal} {The Astrophysical Journal Letters}\ }\textbf {\bibinfo {volume}
  {995}},\ \bibinfo {pages} {L18} (\bibinfo {year} {2025})}\BibitemShut
  {NoStop}%
\bibitem [{\citenamefont {Acernese}\ \emph {et~al.}(2006)\citenamefont
  {Acernese}, \citenamefont {Amico}, \citenamefont {Alshourbagy}, \citenamefont
  {Antonucci}, \citenamefont {Aoudia}, \citenamefont {Avino}, \citenamefont
  {Babusci}, \citenamefont {Ballardin}, \citenamefont {Barone}, \citenamefont
  {Barsotti} \emph {et~al.}}]{acernese2006virgo}%
  \BibitemOpen
  \bibfield  {author} {\bibinfo {author} {\bibfnamefont {F.}~\bibnamefont
  {Acernese}}, \bibinfo {author} {\bibfnamefont {P.}~\bibnamefont {Amico}},
  \bibinfo {author} {\bibfnamefont {M.}~\bibnamefont {Alshourbagy}}, \bibinfo
  {author} {\bibfnamefont {F.}~\bibnamefont {Antonucci}}, \bibinfo {author}
  {\bibfnamefont {S.}~\bibnamefont {Aoudia}}, \bibinfo {author} {\bibfnamefont
  {S.}~\bibnamefont {Avino}}, \bibinfo {author} {\bibfnamefont
  {D.}~\bibnamefont {Babusci}}, \bibinfo {author} {\bibfnamefont
  {G.}~\bibnamefont {Ballardin}}, \bibinfo {author} {\bibfnamefont
  {F.}~\bibnamefont {Barone}}, \bibinfo {author} {\bibfnamefont
  {L.}~\bibnamefont {Barsotti}}, \emph {et~al.},\ }\href
  {https://doi.org/10.1088/0264-9381/23/19/S01} {\bibfield  {journal} {\bibinfo
   {journal} {Classical and Quantum Gravity}\ }\textbf {\bibinfo {volume}
  {23}},\ \bibinfo {pages} {S635} (\bibinfo {year} {2006})}\BibitemShut
  {NoStop}%
\bibitem [{\citenamefont {Aggarwal}\ \emph {et~al.}(2021)\citenamefont
  {Aggarwal}, \citenamefont {Aguiar}, \citenamefont {Bauswein}, \citenamefont
  {Cella}, \citenamefont {Clesse}, \citenamefont {Cruise}, \citenamefont
  {Domcke}, \citenamefont {Figueroa}, \citenamefont {Geraci}, \citenamefont
  {Goryachev} \emph {et~al.}}]{aggarwal2021challenges}%
  \BibitemOpen
  \bibfield  {author} {\bibinfo {author} {\bibfnamefont {N.}~\bibnamefont
  {Aggarwal}}, \bibinfo {author} {\bibfnamefont {O.~D.}\ \bibnamefont
  {Aguiar}}, \bibinfo {author} {\bibfnamefont {A.}~\bibnamefont {Bauswein}},
  \bibinfo {author} {\bibfnamefont {G.}~\bibnamefont {Cella}}, \bibinfo
  {author} {\bibfnamefont {S.}~\bibnamefont {Clesse}}, \bibinfo {author}
  {\bibfnamefont {A.~M.}\ \bibnamefont {Cruise}}, \bibinfo {author}
  {\bibfnamefont {V.}~\bibnamefont {Domcke}}, \bibinfo {author} {\bibfnamefont
  {D.~G.}\ \bibnamefont {Figueroa}}, \bibinfo {author} {\bibfnamefont
  {A.}~\bibnamefont {Geraci}}, \bibinfo {author} {\bibfnamefont
  {M.}~\bibnamefont {Goryachev}}, \emph {et~al.},\ }\href
  {https://doi.org/10.1007/s41114-021-00032-5} {\bibfield  {journal} {\bibinfo
  {journal} {Living Reviews in Relativity}\ }\textbf {\bibinfo {volume} {24}},\
  \bibinfo {pages} {4} (\bibinfo {year} {2021})}\BibitemShut {NoStop}%
\bibitem [{\citenamefont {Aggarwal}\ \emph {et~al.}(2025)\citenamefont
  {Aggarwal}, \citenamefont {Aguiar}, \citenamefont {Blas}, \citenamefont
  {Bauswein}, \citenamefont {Cella}, \citenamefont {Clesse}, \citenamefont
  {Cruise}, \citenamefont {Domcke}, \citenamefont {Ellis}, \citenamefont
  {Figueroa}, \citenamefont {Franciolini}, \citenamefont {Garc{\'i}a-Cely},
  \citenamefont {Geraci}, \citenamefont {Goryachev}, \citenamefont {Grote},
  \citenamefont {Hindmarsh}, \citenamefont {Ito}, \citenamefont {Kopp},
  \citenamefont {Lee}, \citenamefont {Martineau}, \citenamefont {McDonald},
  \citenamefont {Muia}, \citenamefont {Mukund}, \citenamefont {Ottaway},
  \citenamefont {Peloso}, \citenamefont {Peters}, \citenamefont {Quevedo},
  \citenamefont {Ricciardone}, \citenamefont {Ringwald}, \citenamefont
  {Steinlechner}, \citenamefont {Steinlechner}, \citenamefont {Sun},
  \citenamefont {Tamarit}, \citenamefont {Tobar}, \citenamefont {Torrenti},
  \citenamefont {{\"U}nal},\ and\ \citenamefont
  {White}}]{aggarwal2025challenges}%
  \BibitemOpen
  \bibfield  {author} {\bibinfo {author} {\bibfnamefont {N.}~\bibnamefont
  {Aggarwal}}, \bibinfo {author} {\bibfnamefont {O.~D.}\ \bibnamefont
  {Aguiar}}, \bibinfo {author} {\bibfnamefont {D.}~\bibnamefont {Blas}},
  \bibinfo {author} {\bibfnamefont {A.}~\bibnamefont {Bauswein}}, \bibinfo
  {author} {\bibfnamefont {G.}~\bibnamefont {Cella}}, \bibinfo {author}
  {\bibfnamefont {S.}~\bibnamefont {Clesse}}, \bibinfo {author} {\bibfnamefont
  {A.~M.}\ \bibnamefont {Cruise}}, \bibinfo {author} {\bibfnamefont
  {V.}~\bibnamefont {Domcke}}, \bibinfo {author} {\bibfnamefont
  {S.}~\bibnamefont {Ellis}}, \bibinfo {author} {\bibfnamefont {D.~G.}\
  \bibnamefont {Figueroa}}, \bibinfo {author} {\bibfnamefont {G.}~\bibnamefont
  {Franciolini}}, \bibinfo {author} {\bibfnamefont {C.}~\bibnamefont
  {Garc{\'i}a-Cely}}, \bibinfo {author} {\bibfnamefont {A.}~\bibnamefont
  {Geraci}}, \bibinfo {author} {\bibfnamefont {M.}~\bibnamefont {Goryachev}},
  \bibinfo {author} {\bibfnamefont {H.}~\bibnamefont {Grote}}, \bibinfo
  {author} {\bibfnamefont {M.}~\bibnamefont {Hindmarsh}}, \bibinfo {author}
  {\bibfnamefont {A.}~\bibnamefont {Ito}}, \bibinfo {author} {\bibfnamefont
  {J.}~\bibnamefont {Kopp}}, \bibinfo {author} {\bibfnamefont {S.~M.}\
  \bibnamefont {Lee}}, \bibinfo {author} {\bibfnamefont {K.}~\bibnamefont
  {Martineau}}, \bibinfo {author} {\bibfnamefont {J.}~\bibnamefont {McDonald}},
  \bibinfo {author} {\bibfnamefont {F.}~\bibnamefont {Muia}}, \bibinfo {author}
  {\bibfnamefont {N.}~\bibnamefont {Mukund}}, \bibinfo {author} {\bibfnamefont
  {D.}~\bibnamefont {Ottaway}}, \bibinfo {author} {\bibfnamefont
  {M.}~\bibnamefont {Peloso}}, \bibinfo {author} {\bibfnamefont
  {K.}~\bibnamefont {Peters}}, \bibinfo {author} {\bibfnamefont
  {F.}~\bibnamefont {Quevedo}}, \bibinfo {author} {\bibfnamefont
  {A.}~\bibnamefont {Ricciardone}}, \bibinfo {author} {\bibfnamefont
  {A.}~\bibnamefont {Ringwald}}, \bibinfo {author} {\bibfnamefont
  {J.}~\bibnamefont {Steinlechner}}, \bibinfo {author} {\bibfnamefont
  {S.}~\bibnamefont {Steinlechner}}, \bibinfo {author} {\bibfnamefont
  {S.}~\bibnamefont {Sun}}, \bibinfo {author} {\bibfnamefont {C.}~\bibnamefont
  {Tamarit}}, \bibinfo {author} {\bibfnamefont {M.~E.}\ \bibnamefont {Tobar}},
  \bibinfo {author} {\bibfnamefont {F.}~\bibnamefont {Torrenti}}, \bibinfo
  {author} {\bibfnamefont {C.}~\bibnamefont {{\"U}nal}},\ and\ \bibinfo
  {author} {\bibfnamefont {G.}~\bibnamefont {White}},\ }\href
  {https://doi.org/10.1007/s41114-025-00060-5} {\bibfield  {journal} {\bibinfo
  {journal} {Living Reviews in Relativity}\ }\textbf {\bibinfo {volume} {28}},\
  \bibinfo {pages} {10} (\bibinfo {year} {2025})}\BibitemShut {NoStop}%
\bibitem [{\citenamefont {Franciolini}\ \emph
  {et~al.}(2022{\natexlab{a}})\citenamefont {Franciolini}, \citenamefont
  {Kritos}, \citenamefont {Berti},\ and\ \citenamefont
  {Silk}}]{franciolini2022primordial}%
  \BibitemOpen
  \bibfield  {author} {\bibinfo {author} {\bibfnamefont {G.}~\bibnamefont
  {Franciolini}}, \bibinfo {author} {\bibfnamefont {K.}~\bibnamefont {Kritos}},
  \bibinfo {author} {\bibfnamefont {E.}~\bibnamefont {Berti}},\ and\ \bibinfo
  {author} {\bibfnamefont {J.}~\bibnamefont {Silk}},\ }\href
  {https://doi.org/10.1103/PhysRevD.106.083529} {\bibfield  {journal} {\bibinfo
   {journal} {Physical Review D}\ }\textbf {\bibinfo {volume} {106}},\ \bibinfo
  {pages} {083529} (\bibinfo {year} {2022}{\natexlab{a}})}\BibitemShut
  {NoStop}%
\bibitem [{\citenamefont {Krasnov}\ and\ \citenamefont
  {Nikulin}(2023)}]{krasnov2023mechanisms}%
  \BibitemOpen
  \bibfield  {author} {\bibinfo {author} {\bibfnamefont {M.~A.}\ \bibnamefont
  {Krasnov}}\ and\ \bibinfo {author} {\bibfnamefont {V.~V.}\ \bibnamefont
  {Nikulin}},\ }\href {https://doi.org/10.3390/particles6020033} {\bibfield
  {journal} {\bibinfo  {journal} {Particles}\ }\textbf {\bibinfo {volume}
  {6}},\ \bibinfo {pages} {580} (\bibinfo {year} {2023})}\BibitemShut {NoStop}%
\bibitem [{\citenamefont {Profumo}\ \emph {et~al.}(2025)\citenamefont
  {Profumo}, \citenamefont {Brown}, \citenamefont {Ewasiuk}, \citenamefont
  {Ricarte},\ and\ \citenamefont {Su}}]{profumo2025maximal}%
  \BibitemOpen
  \bibfield  {author} {\bibinfo {author} {\bibfnamefont {S.}~\bibnamefont
  {Profumo}}, \bibinfo {author} {\bibfnamefont {L.}~\bibnamefont {Brown}},
  \bibinfo {author} {\bibfnamefont {C.}~\bibnamefont {Ewasiuk}}, \bibinfo
  {author} {\bibfnamefont {S.}~\bibnamefont {Ricarte}},\ and\ \bibinfo {author}
  {\bibfnamefont {H.}~\bibnamefont {Su}},\ }\href
  {https://doi.org/10.1103/PhysRevD.111.063072} {\bibfield  {journal} {\bibinfo
   {journal} {Physical Review D}\ }\textbf {\bibinfo {volume} {111}},\ \bibinfo
  {pages} {063072} (\bibinfo {year} {2025})}\BibitemShut {NoStop}%
\bibitem [{\citenamefont {Gasparotto}\ \emph {et~al.}(2025)\citenamefont
  {Gasparotto}, \citenamefont {Franciolini},\ and\ \citenamefont
  {Domcke}}]{gasparotto2025gravitational}%
  \BibitemOpen
  \bibfield  {author} {\bibinfo {author} {\bibfnamefont {S.}~\bibnamefont
  {Gasparotto}}, \bibinfo {author} {\bibfnamefont {G.}~\bibnamefont
  {Franciolini}},\ and\ \bibinfo {author} {\bibfnamefont {V.}~\bibnamefont
  {Domcke}},\ }\href {https://doi.org/10.1103/ngfw-dvwz} {\bibfield  {journal}
  {\bibinfo  {journal} {Physical Review D}\ }\textbf {\bibinfo {volume}
  {112}},\ \bibinfo {pages} {103021} (\bibinfo {year} {2025})}\BibitemShut
  {NoStop}%
\bibitem [{\citenamefont {Vaskonen}\ and\ \citenamefont
  {Veerm{\"a}e}(2020)}]{vaskonen2020lower}%
  \BibitemOpen
  \bibfield  {author} {\bibinfo {author} {\bibfnamefont {V.}~\bibnamefont
  {Vaskonen}}\ and\ \bibinfo {author} {\bibfnamefont {H.}~\bibnamefont
  {Veerm{\"a}e}},\ }\href {https://doi.org/10.1103/physrevd.101.043015}
  {\bibfield  {journal} {\bibinfo  {journal} {Physical Review D}\ }\textbf
  {\bibinfo {volume} {101}},\ \bibinfo {pages} {043015} (\bibinfo {year}
  {2020})}\BibitemShut {NoStop}%
\bibitem [{\citenamefont {Franciolini}\ \emph
  {et~al.}(2022{\natexlab{b}})\citenamefont {Franciolini}, \citenamefont
  {Maharana},\ and\ \citenamefont {Muia}}]{franciolini2022hunt}%
  \BibitemOpen
  \bibfield  {author} {\bibinfo {author} {\bibfnamefont {G.}~\bibnamefont
  {Franciolini}}, \bibinfo {author} {\bibfnamefont {A.}~\bibnamefont
  {Maharana}},\ and\ \bibinfo {author} {\bibfnamefont {F.}~\bibnamefont
  {Muia}},\ }\href {https://doi.org/10.1103/PhysRevD.106.103520} {\bibfield
  {journal} {\bibinfo  {journal} {Physical Review D}\ }\textbf {\bibinfo
  {volume} {106}},\ \bibinfo {pages} {103520} (\bibinfo {year}
  {2022}{\natexlab{b}})}\BibitemShut {NoStop}%
\bibitem [{\citenamefont {Arvanitaki}\ \emph {et~al.}(2015)\citenamefont
  {Arvanitaki}, \citenamefont {Baryakhtar},\ and\ \citenamefont
  {Huang}}]{arvanitaki2015discovering}%
  \BibitemOpen
  \bibfield  {author} {\bibinfo {author} {\bibfnamefont {A.}~\bibnamefont
  {Arvanitaki}}, \bibinfo {author} {\bibfnamefont {M.}~\bibnamefont
  {Baryakhtar}},\ and\ \bibinfo {author} {\bibfnamefont {X.}~\bibnamefont
  {Huang}},\ }\href {https://doi.org/10.1103/PhysRevD.91.084011} {\bibfield
  {journal} {\bibinfo  {journal} {Physical Review D}\ }\textbf {\bibinfo
  {volume} {91}},\ \bibinfo {pages} {084011} (\bibinfo {year}
  {2015})}\BibitemShut {NoStop}%
\bibitem [{\citenamefont {Clarke}\ \emph {et~al.}(2020)\citenamefont {Clarke},
  \citenamefont {Copeland},\ and\ \citenamefont
  {Moss}}]{clarke2020constraints}%
  \BibitemOpen
  \bibfield  {author} {\bibinfo {author} {\bibfnamefont {T.~J.}\ \bibnamefont
  {Clarke}}, \bibinfo {author} {\bibfnamefont {E.~J.}\ \bibnamefont
  {Copeland}},\ and\ \bibinfo {author} {\bibfnamefont {A.}~\bibnamefont
  {Moss}},\ }\href {https://doi.org/10.1088/1475-7516/2020/10/002} {\bibfield
  {journal} {\bibinfo  {journal} {Journal of Cosmology and Astroparticle
  Physics}\ }\textbf {\bibinfo {volume} {2020}}\bibinfo  {number} { (10)},\
  \bibinfo {pages} {002}}\BibitemShut {NoStop}%
\bibitem [{\citenamefont {Blas}\ \emph {et~al.}(2026)\citenamefont {Blas},
  \citenamefont {Casalderrey-Solana}, \citenamefont {Mateos},\ and\
  \citenamefont {Sanchez-Garitaonandia}}]{blas2026megahertz}%
  \BibitemOpen
\bibfield  {number} {  }\bibfield  {author} {\bibinfo {author} {\bibfnamefont
  {D.}~\bibnamefont {Blas}}, \bibinfo {author} {\bibfnamefont {J.}~\bibnamefont
  {Casalderrey-Solana}}, \bibinfo {author} {\bibfnamefont {D.}~\bibnamefont
  {Mateos}},\ and\ \bibinfo {author} {\bibfnamefont {M.}~\bibnamefont
  {Sanchez-Garitaonandia}},\ }\href {https://doi.org/10.1103/6yz9-94ql}
  {\bibfield  {journal} {\bibinfo  {journal} {Physical Review Letters}\
  }\textbf {\bibinfo {volume} {136}},\ \bibinfo {pages} {101401} (\bibinfo
  {year} {2026})}\BibitemShut {NoStop}%
\bibitem [{\citenamefont {Bleau}\ \emph {et~al.}(2026)\citenamefont {Bleau},
  \citenamefont {Kopp}, \citenamefont {Lee},\ and\ \citenamefont {van~de
  Vis}}]{bleau2026high}%
  \BibitemOpen
  \bibfield  {author} {\bibinfo {author} {\bibfnamefont {K.}~\bibnamefont
  {Bleau}}, \bibinfo {author} {\bibfnamefont {J.}~\bibnamefont {Kopp}},
  \bibinfo {author} {\bibfnamefont {J.}~\bibnamefont {Lee}},\ and\ \bibinfo
  {author} {\bibfnamefont {J.}~\bibnamefont {van~de Vis}},\ }\href@noop {}
  {\bibinfo {title} {High-frequency gravitational waves from phase transitions
  in nascent neutron stars}},\ \bibinfo {howpublished} {arXiv:2603.18153}
  (\bibinfo {year} {2026}),\ \Eprint {https://arxiv.org/abs/2603.18153}
  {arXiv:2603.18153} \BibitemShut {NoStop}%
\bibitem [{\citenamefont {Siemens}\ \emph {et~al.}(2007)\citenamefont
  {Siemens}, \citenamefont {Mandic},\ and\ \citenamefont
  {Creighton}}]{siemens2007gravitational}%
  \BibitemOpen
  \bibfield  {author} {\bibinfo {author} {\bibfnamefont {X.}~\bibnamefont
  {Siemens}}, \bibinfo {author} {\bibfnamefont {V.}~\bibnamefont {Mandic}},\
  and\ \bibinfo {author} {\bibfnamefont {J.}~\bibnamefont {Creighton}},\ }\href
  {https://doi.org/10.1103/PhysRevLett.98.111101} {\bibfield  {journal}
  {\bibinfo  {journal} {Physical Review Letters}\ }\textbf {\bibinfo {volume}
  {98}},\ \bibinfo {pages} {111101} (\bibinfo {year} {2007})}\BibitemShut
  {NoStop}%
\bibitem [{\citenamefont {Lawrence}\ \emph {et~al.}(2023)\citenamefont
  {Lawrence}, \citenamefont {Turbang}, \citenamefont {Matas}, \citenamefont
  {Renzini}, \citenamefont {van Remortel},\ and\ \citenamefont
  {Romano}}]{lawrence2023stochastic}%
  \BibitemOpen
  \bibfield  {author} {\bibinfo {author} {\bibfnamefont {J.}~\bibnamefont
  {Lawrence}}, \bibinfo {author} {\bibfnamefont {K.}~\bibnamefont {Turbang}},
  \bibinfo {author} {\bibfnamefont {A.}~\bibnamefont {Matas}}, \bibinfo
  {author} {\bibfnamefont {A.~I.}\ \bibnamefont {Renzini}}, \bibinfo {author}
  {\bibfnamefont {N.}~\bibnamefont {van Remortel}},\ and\ \bibinfo {author}
  {\bibfnamefont {J.}~\bibnamefont {Romano}},\ }\href
  {https://doi.org/10.1103/PhysRevD.107.103026} {\bibfield  {journal} {\bibinfo
   {journal} {Physical Review D}\ }\textbf {\bibinfo {volume} {107}},\ \bibinfo
  {pages} {103026} (\bibinfo {year} {2023})}\BibitemShut {NoStop}%
\bibitem [{\citenamefont {Muia}\ \emph {et~al.}(2025)\citenamefont {Muia},
  \citenamefont {Ringwald},\ and\ \citenamefont {Tamarit}}]{muia2025high}%
  \BibitemOpen
  \bibfield  {author} {\bibinfo {author} {\bibfnamefont {F.}~\bibnamefont
  {Muia}}, \bibinfo {author} {\bibfnamefont {A.}~\bibnamefont {Ringwald}},\
  and\ \bibinfo {author} {\bibfnamefont {C.}~\bibnamefont {Tamarit}},\ }\href
  {https://doi.org/10.5281/zenodo.15720443} {\bibinfo {title} {High frequency
  gravitational wave plotter: Stochastic signals}},\ \bibinfo {howpublished}
  {Zenodo, version 1} (\bibinfo {year} {2025})\BibitemShut {NoStop}%
\bibitem [{\citenamefont {Vinante}(2006)}]{vinante2006present}%
  \BibitemOpen
  \bibfield  {author} {\bibinfo {author} {\bibfnamefont {A.}~\bibnamefont
  {Vinante}},\ }\href {https://doi.org/10.1088/0264-9381/23/8/S14} {\bibfield
  {journal} {\bibinfo  {journal} {Classical and Quantum Gravity}\ }\textbf
  {\bibinfo {volume} {23}},\ \bibinfo {pages} {S103} (\bibinfo {year}
  {2006})},\ \bibinfo {note} {for the {AURIGA} Collaboration}\BibitemShut
  {NoStop}%
\bibitem [{\citenamefont {Gottardi}\ \emph {et~al.}(2007)\citenamefont
  {Gottardi}, \citenamefont {De~Waard}, \citenamefont {Usenko}, \citenamefont
  {Frossati}, \citenamefont {Podt}, \citenamefont {Flokstra}, \citenamefont
  {Bassan}, \citenamefont {Fafone}, \citenamefont {Minenkov},\ and\
  \citenamefont {Rocchi}}]{gottardi2007sensitivity}%
  \BibitemOpen
  \bibfield  {author} {\bibinfo {author} {\bibfnamefont {L.}~\bibnamefont
  {Gottardi}}, \bibinfo {author} {\bibfnamefont {A.}~\bibnamefont {De~Waard}},
  \bibinfo {author} {\bibfnamefont {O.}~\bibnamefont {Usenko}}, \bibinfo
  {author} {\bibfnamefont {G.}~\bibnamefont {Frossati}}, \bibinfo {author}
  {\bibfnamefont {M.}~\bibnamefont {Podt}}, \bibinfo {author} {\bibfnamefont
  {J.}~\bibnamefont {Flokstra}}, \bibinfo {author} {\bibfnamefont
  {M.}~\bibnamefont {Bassan}}, \bibinfo {author} {\bibfnamefont
  {V.}~\bibnamefont {Fafone}}, \bibinfo {author} {\bibfnamefont
  {Y.}~\bibnamefont {Minenkov}},\ and\ \bibinfo {author} {\bibfnamefont
  {A.}~\bibnamefont {Rocchi}},\ }\href
  {https://doi.org/10.1103/physrevd.76.102005} {\bibfield  {journal} {\bibinfo
  {journal} {Physical Review D—Particles, Fields, Gravitation, and
  Cosmology}\ }\textbf {\bibinfo {volume} {76}},\ \bibinfo {pages} {102005}
  (\bibinfo {year} {2007})}\BibitemShut {NoStop}%
\bibitem [{\citenamefont {Tobar}\ and\ \citenamefont
  {Blair}(1995)}]{tobar1995sensitivity}%
  \BibitemOpen
  \bibfield  {author} {\bibinfo {author} {\bibfnamefont {M.~E.}\ \bibnamefont
  {Tobar}}\ and\ \bibinfo {author} {\bibfnamefont {D.~G.}\ \bibnamefont
  {Blair}},\ }\href {https://doi.org/10.1063/1.1146503} {\bibfield  {journal}
  {\bibinfo  {journal} {Review of scientific instruments}\ }\textbf {\bibinfo
  {volume} {66}},\ \bibinfo {pages} {2751} (\bibinfo {year}
  {1995})}\BibitemShut {NoStop}%
\bibitem [{\citenamefont {Tobar}\ \emph {et~al.}(1995)\citenamefont {Tobar},
  \citenamefont {Blair}, \citenamefont {Ivanov}, \citenamefont {Van~Kann},
  \citenamefont {Linthorne}, \citenamefont {Turner},\ and\ \citenamefont
  {Heng}}]{tobar1995university}%
  \BibitemOpen
  \bibfield  {author} {\bibinfo {author} {\bibfnamefont {M.}~\bibnamefont
  {Tobar}}, \bibinfo {author} {\bibfnamefont {D.}~\bibnamefont {Blair}},
  \bibinfo {author} {\bibfnamefont {E.}~\bibnamefont {Ivanov}}, \bibinfo
  {author} {\bibfnamefont {F.}~\bibnamefont {Van~Kann}}, \bibinfo {author}
  {\bibfnamefont {N.}~\bibnamefont {Linthorne}}, \bibinfo {author}
  {\bibfnamefont {P.}~\bibnamefont {Turner}},\ and\ \bibinfo {author}
  {\bibfnamefont {I.}~\bibnamefont {Heng}},\ }\href
  {https://doi.org/10.1071/PH951007} {\bibfield  {journal} {\bibinfo  {journal}
  {Australian Journal of Physics}\ }\textbf {\bibinfo {volume} {48}},\ \bibinfo
  {pages} {1007} (\bibinfo {year} {1995})}\BibitemShut {NoStop}%
\bibitem [{\citenamefont {Tobar}(1995)}]{Tobar1995CharacterizingDetectors}%
  \BibitemOpen
  \bibfield  {author} {\bibinfo {author} {\bibfnamefont {M.~E.}\ \bibnamefont
  {Tobar}},\ }\href {https://doi.org/10.1088/0022-3727/28/8/025} {\bibfield
  {journal} {\bibinfo  {journal} {Journal of Physics D: Applied Physics}\
  }\textbf {\bibinfo {volume} {28}},\ \bibinfo {pages} {1729} (\bibinfo {year}
  {1995})}\BibitemShut {NoStop}%
\bibitem [{\citenamefont {Blair}\ \emph {et~al.}(1995)\citenamefont {Blair},
  \citenamefont {Ivanov}, \citenamefont {Tobar}, \citenamefont {Turner},
  \citenamefont {Van~Kann},\ and\ \citenamefont {Heng}}]{Blair1995HighReadout}%
  \BibitemOpen
  \bibfield  {author} {\bibinfo {author} {\bibfnamefont {D.~G.}\ \bibnamefont
  {Blair}}, \bibinfo {author} {\bibfnamefont {E.~N.}\ \bibnamefont {Ivanov}},
  \bibinfo {author} {\bibfnamefont {M.~E.}\ \bibnamefont {Tobar}}, \bibinfo
  {author} {\bibfnamefont {P.~J.}\ \bibnamefont {Turner}}, \bibinfo {author}
  {\bibfnamefont {F.}~\bibnamefont {Van~Kann}},\ and\ \bibinfo {author}
  {\bibfnamefont {I.~S.}\ \bibnamefont {Heng}},\ }\href
  {https://doi.org/10.1103/PhysRevLett.74.1908} {\bibfield  {journal} {\bibinfo
   {journal} {Physical Review Letters}\ }\textbf {\bibinfo {volume} {74}},\
  \bibinfo {pages} {1908} (\bibinfo {year} {1995})}\BibitemShut {NoStop}%
\bibitem [{\citenamefont {Goryachev}\ and\ \citenamefont
  {Tobar}(2014)}]{goryachev2014gravitational}%
  \BibitemOpen
  \bibfield  {author} {\bibinfo {author} {\bibfnamefont {M.}~\bibnamefont
  {Goryachev}}\ and\ \bibinfo {author} {\bibfnamefont {M.~E.}\ \bibnamefont
  {Tobar}},\ }\href {https://doi.org/10.1103/PhysRevD.90.102005} {\bibfield
  {journal} {\bibinfo  {journal} {Physical Review D}\ }\textbf {\bibinfo
  {volume} {90}},\ \bibinfo {pages} {102005} (\bibinfo {year} {2014})},\
  \Eprint {https://arxiv.org/abs/1410.2334} {arXiv:1410.2334} \BibitemShut
  {NoStop}%
\bibitem [{\citenamefont {Goryachev}\ \emph {et~al.}(2021)\citenamefont
  {Goryachev}, \citenamefont {Campbell}, \citenamefont {Heng}, \citenamefont
  {Galliou}, \citenamefont {Ivanov},\ and\ \citenamefont
  {Tobar}}]{goryachev2021rare}%
  \BibitemOpen
  \bibfield  {author} {\bibinfo {author} {\bibfnamefont {M.}~\bibnamefont
  {Goryachev}}, \bibinfo {author} {\bibfnamefont {W.~M.}\ \bibnamefont
  {Campbell}}, \bibinfo {author} {\bibfnamefont {I.~S.}\ \bibnamefont {Heng}},
  \bibinfo {author} {\bibfnamefont {S.}~\bibnamefont {Galliou}}, \bibinfo
  {author} {\bibfnamefont {E.~N.}\ \bibnamefont {Ivanov}},\ and\ \bibinfo
  {author} {\bibfnamefont {M.~E.}\ \bibnamefont {Tobar}},\ }\href
  {https://doi.org/10.1103/PhysRevLett.127.071102} {\bibfield  {journal}
  {\bibinfo  {journal} {Physical Review Letters}\ }\textbf {\bibinfo {volume}
  {127}},\ \bibinfo {pages} {071102} (\bibinfo {year} {2021})}\BibitemShut
  {NoStop}%
\bibitem [{\citenamefont {Campbell}\ \emph {et~al.}(2023)\citenamefont
  {Campbell}, \citenamefont {Goryachev},\ and\ \citenamefont
  {Tobar}}]{campbell2023multi}%
  \BibitemOpen
  \bibfield  {author} {\bibinfo {author} {\bibfnamefont {W.~M.}\ \bibnamefont
  {Campbell}}, \bibinfo {author} {\bibfnamefont {M.}~\bibnamefont
  {Goryachev}},\ and\ \bibinfo {author} {\bibfnamefont {M.~E.}\ \bibnamefont
  {Tobar}},\ }\href {https://doi.org/10.1038/s41598-023-35670-y} {\bibfield
  {journal} {\bibinfo  {journal} {Scientific reports}\ }\textbf {\bibinfo
  {volume} {13}},\ \bibinfo {pages} {10638} (\bibinfo {year}
  {2023})}\BibitemShut {NoStop}%
\bibitem [{\citenamefont {Campbell}\ \emph
  {et~al.}(2025{\natexlab{a}})\citenamefont {Campbell}, \citenamefont
  {Parashar}, \citenamefont {Mariani}, \citenamefont {Tobar},\ and\
  \citenamefont {Goryachev}}]{campbell2025low}%
  \BibitemOpen
  \bibfield  {author} {\bibinfo {author} {\bibfnamefont {W.~M.}\ \bibnamefont
  {Campbell}}, \bibinfo {author} {\bibfnamefont {S.}~\bibnamefont {Parashar}},
  \bibinfo {author} {\bibfnamefont {L.}~\bibnamefont {Mariani}}, \bibinfo
  {author} {\bibfnamefont {M.~E.}\ \bibnamefont {Tobar}},\ and\ \bibinfo
  {author} {\bibfnamefont {M.}~\bibnamefont {Goryachev}},\ }\href
  {https://doi.org/10.1103/PhysRevB.111.214106} {\bibfield  {journal} {\bibinfo
   {journal} {Physical Review B}\ }\textbf {\bibinfo {volume} {111}},\ \bibinfo
  {pages} {214106} (\bibinfo {year} {2025}{\natexlab{a}})}\BibitemShut
  {NoStop}%
\bibitem [{\citenamefont {Campbell}\ \emph
  {et~al.}(2025{\natexlab{b}})\citenamefont {Campbell}, \citenamefont
  {Mariani}, \citenamefont {Tobar},\ and\ \citenamefont {Goryachev}}]{MAGEPBH}%
  \BibitemOpen
  \bibfield  {author} {\bibinfo {author} {\bibfnamefont {W.~M.}\ \bibnamefont
  {Campbell}}, \bibinfo {author} {\bibfnamefont {L.}~\bibnamefont {Mariani}},
  \bibinfo {author} {\bibfnamefont {M.~E.}\ \bibnamefont {Tobar}},\ and\
  \bibinfo {author} {\bibfnamefont {M.}~\bibnamefont {Goryachev}},\ }\href
  {https://doi.org/10.1103/c1kj-rj3c} {\bibfield  {journal} {\bibinfo
  {journal} {Phys. Rev. Lett.}\ }\textbf {\bibinfo {volume} {135}},\ \bibinfo
  {pages} {251402} (\bibinfo {year} {2025}{\natexlab{b}})}\BibitemShut
  {NoStop}%
\bibitem [{\citenamefont {Albani}\ \emph {et~al.}(2025)\citenamefont {Albani},
  \citenamefont {Borghesi}, \citenamefont {Canonica}, \citenamefont {Carobene},
  \citenamefont {De~Guio}, \citenamefont {Faverzani}, \citenamefont {Ferri},
  \citenamefont {Gerosa}, \citenamefont {Ghezzi}, \citenamefont {Giachero}
  \emph {et~al.}}]{albani2025array}%
  \BibitemOpen
  \bibfield  {author} {\bibinfo {author} {\bibfnamefont {G.}~\bibnamefont
  {Albani}}, \bibinfo {author} {\bibfnamefont {M.}~\bibnamefont {Borghesi}},
  \bibinfo {author} {\bibfnamefont {L.}~\bibnamefont {Canonica}}, \bibinfo
  {author} {\bibfnamefont {R.}~\bibnamefont {Carobene}}, \bibinfo {author}
  {\bibfnamefont {F.}~\bibnamefont {De~Guio}}, \bibinfo {author} {\bibfnamefont
  {M.}~\bibnamefont {Faverzani}}, \bibinfo {author} {\bibfnamefont
  {E.}~\bibnamefont {Ferri}}, \bibinfo {author} {\bibfnamefont
  {R.}~\bibnamefont {Gerosa}}, \bibinfo {author} {\bibfnamefont
  {A.}~\bibnamefont {Ghezzi}}, \bibinfo {author} {\bibfnamefont
  {A.}~\bibnamefont {Giachero}}, \emph {et~al.},\ }\href
  {https://doi.org/10.3390/galaxies13040094} {\bibfield  {journal} {\bibinfo
  {journal} {Galaxies}\ }\textbf {\bibinfo {volume} {13}},\ \bibinfo {pages}
  {94} (\bibinfo {year} {2025})}\BibitemShut {NoStop}%
\bibitem [{\citenamefont {Domcke}\ \emph {et~al.}(2025)\citenamefont {Domcke},
  \citenamefont {Ellis},\ and\ \citenamefont {Rodd}}]{domcke2025magnets}%
  \BibitemOpen
  \bibfield  {author} {\bibinfo {author} {\bibfnamefont {V.}~\bibnamefont
  {Domcke}}, \bibinfo {author} {\bibfnamefont {S.~A.}\ \bibnamefont {Ellis}},\
  and\ \bibinfo {author} {\bibfnamefont {N.~L.}\ \bibnamefont {Rodd}},\ }\href
  {https://doi.org/10.1103/966v-r5fm} {\bibfield  {journal} {\bibinfo
  {journal} {Physical Review Letters}\ }\textbf {\bibinfo {volume} {134}},\
  \bibinfo {pages} {231401} (\bibinfo {year} {2025})}\BibitemShut {NoStop}%
\bibitem [{\citenamefont {Arvanitaki}\ and\ \citenamefont
  {Geraci}(2013)}]{arvanitaki2013detecting}%
  \BibitemOpen
  \bibfield  {author} {\bibinfo {author} {\bibfnamefont {A.}~\bibnamefont
  {Arvanitaki}}\ and\ \bibinfo {author} {\bibfnamefont {A.~A.}\ \bibnamefont
  {Geraci}},\ }\href {https://doi.org/10.1103/PhysRevLett.110.071105}
  {\bibfield  {journal} {\bibinfo  {journal} {Physical review letters}\
  }\textbf {\bibinfo {volume} {110}},\ \bibinfo {pages} {071105} (\bibinfo
  {year} {2013})}\BibitemShut {NoStop}%
\bibitem [{\citenamefont {Carney}\ \emph {et~al.}(2025)\citenamefont {Carney},
  \citenamefont {Higgins}, \citenamefont {Marocco},\ and\ \citenamefont
  {Wentzel}}]{carney2025superconducting}%
  \BibitemOpen
  \bibfield  {author} {\bibinfo {author} {\bibfnamefont {D.}~\bibnamefont
  {Carney}}, \bibinfo {author} {\bibfnamefont {G.}~\bibnamefont {Higgins}},
  \bibinfo {author} {\bibfnamefont {G.}~\bibnamefont {Marocco}},\ and\ \bibinfo
  {author} {\bibfnamefont {M.}~\bibnamefont {Wentzel}},\ }\href
  {https://doi.org/10.1103/PhysRevLett.134.181402} {\bibfield  {journal}
  {\bibinfo  {journal} {Physical Review Letters}\ }\textbf {\bibinfo {volume}
  {134}},\ \bibinfo {pages} {181402} (\bibinfo {year} {2025})}\BibitemShut
  {NoStop}%
\bibitem [{\citenamefont {Tobar}\ \emph {et~al.}(1999)\citenamefont {Tobar},
  \citenamefont {Suzuki},\ and\ \citenamefont {Kuroda}}]{tobar1999detecting}%
  \BibitemOpen
  \bibfield  {author} {\bibinfo {author} {\bibfnamefont {M.~E.}\ \bibnamefont
  {Tobar}}, \bibinfo {author} {\bibfnamefont {T.}~\bibnamefont {Suzuki}},\ and\
  \bibinfo {author} {\bibfnamefont {K.}~\bibnamefont {Kuroda}},\ }\href
  {https://doi.org/10.1103/PhysRevD.59.102002} {\bibfield  {journal} {\bibinfo
  {journal} {Physical Review D}\ }\textbf {\bibinfo {volume} {59}},\ \bibinfo
  {pages} {102002} (\bibinfo {year} {1999})}\BibitemShut {NoStop}%
\bibitem [{\citenamefont {Wenskat}\ \emph {et~al.}(2026)\citenamefont
  {Wenskat}, \citenamefont {Giaccone}, \citenamefont {Branlard}, \citenamefont
  {Chouhan}, \citenamefont {Dokuyucu}, \citenamefont {Fischer}, \citenamefont
  {Gonin}, \citenamefont {Grassellino}, \citenamefont {Hillert}, \citenamefont
  {Khabiboulline} \emph {et~al.}}]{wenskat2026detection}%
  \BibitemOpen
  \bibfield  {author} {\bibinfo {author} {\bibfnamefont {M.}~\bibnamefont
  {Wenskat}}, \bibinfo {author} {\bibfnamefont {B.}~\bibnamefont {Giaccone}},
  \bibinfo {author} {\bibfnamefont {J.}~\bibnamefont {Branlard}}, \bibinfo
  {author} {\bibfnamefont {V.}~\bibnamefont {Chouhan}}, \bibinfo {author}
  {\bibfnamefont {C.}~\bibnamefont {Dokuyucu}}, \bibinfo {author}
  {\bibfnamefont {L.}~\bibnamefont {Fischer}}, \bibinfo {author} {\bibfnamefont
  {I.}~\bibnamefont {Gonin}}, \bibinfo {author} {\bibfnamefont
  {A.}~\bibnamefont {Grassellino}}, \bibinfo {author} {\bibfnamefont
  {W.}~\bibnamefont {Hillert}}, \bibinfo {author} {\bibfnamefont
  {T.}~\bibnamefont {Khabiboulline}}, \emph {et~al.},\ }\href@noop {} {\bibinfo
  {title} {Detection of high-frequency gravitational waves using srf
  cavities}},\ \bibinfo {howpublished} {arXiv:2601.18719} (\bibinfo {year}
  {2026}),\ \Eprint {https://arxiv.org/abs/2601.18719} {arXiv:2601.18719}
  \BibitemShut {NoStop}%
\bibitem [{\citenamefont {Fischer}\ \emph {et~al.}(2025)\citenamefont
  {Fischer}, \citenamefont {Giaccone}, \citenamefont {Gonin}, \citenamefont
  {Grassellino}, \citenamefont {Hillert}, \citenamefont {Khabiboulline},
  \citenamefont {Krokotsch}, \citenamefont {Moortgat-Pick}, \citenamefont
  {Muhs}, \citenamefont {Orlov} \emph {et~al.}}]{fischer2025first}%
  \BibitemOpen
  \bibfield  {author} {\bibinfo {author} {\bibfnamefont {L.}~\bibnamefont
  {Fischer}}, \bibinfo {author} {\bibfnamefont {B.}~\bibnamefont {Giaccone}},
  \bibinfo {author} {\bibfnamefont {I.}~\bibnamefont {Gonin}}, \bibinfo
  {author} {\bibfnamefont {A.}~\bibnamefont {Grassellino}}, \bibinfo {author}
  {\bibfnamefont {W.}~\bibnamefont {Hillert}}, \bibinfo {author} {\bibfnamefont
  {T.}~\bibnamefont {Khabiboulline}}, \bibinfo {author} {\bibfnamefont
  {T.}~\bibnamefont {Krokotsch}}, \bibinfo {author} {\bibfnamefont
  {G.}~\bibnamefont {Moortgat-Pick}}, \bibinfo {author} {\bibfnamefont
  {A.}~\bibnamefont {Muhs}}, \bibinfo {author} {\bibfnamefont {Y.}~\bibnamefont
  {Orlov}}, \emph {et~al.},\ }\href {https://doi.org/10.1088/1361-6382/add8da}
  {\bibfield  {journal} {\bibinfo  {journal} {Classical and Quantum Gravity}\
  }\textbf {\bibinfo {volume} {42}},\ \bibinfo {pages} {115015} (\bibinfo
  {year} {2025})}\BibitemShut {NoStop}%
\bibitem [{\citenamefont {Gertsenshtein}(1962)}]{gertsenshtein1962wave}%
  \BibitemOpen
  \bibfield  {author} {\bibinfo {author} {\bibfnamefont {M.}~\bibnamefont
  {Gertsenshtein}},\ }\href
  {https://jetp.ras.ru/cgi-bin/e/index/e/14/1/p84?a=list} {\bibfield  {journal}
  {\bibinfo  {journal} {Sov. Phys. JETP}\ }\textbf {\bibinfo {volume} {14}},\
  \bibinfo {pages} {84} (\bibinfo {year} {1962})}\BibitemShut {NoStop}%
\bibitem [{\citenamefont {Zel’dovich}(1973)}]{zel1973electromagnetic}%
  \BibitemOpen
  \bibfield  {author} {\bibinfo {author} {\bibfnamefont {Y.~B.}\ \bibnamefont
  {Zel’dovich}},\ }\href@noop {} {\bibfield  {journal} {\bibinfo  {journal}
  {Zh. Eksp. Teor. Fiz}\ }\textbf {\bibinfo {volume} {65}},\ \bibinfo {pages}
  {1311} (\bibinfo {year} {1973})}\BibitemShut {NoStop}%
\bibitem [{\citenamefont {Berlin}\ \emph {et~al.}(2022)\citenamefont {Berlin},
  \citenamefont {Blas}, \citenamefont {D'Agnolo}, \citenamefont {Ellis},
  \citenamefont {Harnik}, \citenamefont {Kahn},\ and\ \citenamefont
  {Sch{\"u}tte-Engel}}]{berlin2022detecting}%
  \BibitemOpen
  \bibfield  {author} {\bibinfo {author} {\bibfnamefont {A.}~\bibnamefont
  {Berlin}}, \bibinfo {author} {\bibfnamefont {D.}~\bibnamefont {Blas}},
  \bibinfo {author} {\bibfnamefont {R.~T.}\ \bibnamefont {D'Agnolo}}, \bibinfo
  {author} {\bibfnamefont {S.~A.~R.}\ \bibnamefont {Ellis}}, \bibinfo {author}
  {\bibfnamefont {R.}~\bibnamefont {Harnik}}, \bibinfo {author} {\bibfnamefont
  {Y.}~\bibnamefont {Kahn}},\ and\ \bibinfo {author} {\bibfnamefont
  {J.}~\bibnamefont {Sch{\"u}tte-Engel}},\ }\href
  {https://doi.org/10.1103/PhysRevD.105.116011} {\bibfield  {journal} {\bibinfo
   {journal} {Physical Review D}\ }\textbf {\bibinfo {volume} {105}},\ \bibinfo
  {pages} {116011} (\bibinfo {year} {2022})}\BibitemShut {NoStop}%
\bibitem [{\citenamefont {Peccei}\ and\ \citenamefont
  {Quinn}(1977)}]{peccei1977constraints}%
  \BibitemOpen
  \bibfield  {author} {\bibinfo {author} {\bibfnamefont {R.~D.}\ \bibnamefont
  {Peccei}}\ and\ \bibinfo {author} {\bibfnamefont {H.~R.}\ \bibnamefont
  {Quinn}},\ }\href {https://doi.org/10.1103/PhysRevD.16.1791} {\bibfield
  {journal} {\bibinfo  {journal} {Physical Review D}\ }\textbf {\bibinfo
  {volume} {16}},\ \bibinfo {pages} {1791} (\bibinfo {year}
  {1977})}\BibitemShut {NoStop}%
\bibitem [{\citenamefont {Sikivie}(1983)}]{sikivie1983experimental}%
  \BibitemOpen
  \bibfield  {author} {\bibinfo {author} {\bibfnamefont {P.}~\bibnamefont
  {Sikivie}},\ }\href {https://doi.org/10.1103/PhysRevLett.51.1415} {\bibfield
  {journal} {\bibinfo  {journal} {Physical Review Letters}\ }\textbf {\bibinfo
  {volume} {51}},\ \bibinfo {pages} {1415} (\bibinfo {year}
  {1983})}\BibitemShut {NoStop}%
\bibitem [{\citenamefont {Alesini}\ \emph {et~al.}(2023)\citenamefont
  {Alesini}, \citenamefont {Babusci}, \citenamefont {Beltrame}, \citenamefont
  {Bossi}, \citenamefont {Ciambrone}, \citenamefont {D’Elia}, \citenamefont
  {Di~Gioacchino}, \citenamefont {Di~Pirro}, \citenamefont {D{\"o}brich},
  \citenamefont {Falferi} \emph {et~al.}}]{alesini2023future}%
  \BibitemOpen
  \bibfield  {author} {\bibinfo {author} {\bibfnamefont {D.}~\bibnamefont
  {Alesini}}, \bibinfo {author} {\bibfnamefont {D.}~\bibnamefont {Babusci}},
  \bibinfo {author} {\bibfnamefont {P.}~\bibnamefont {Beltrame}}, \bibinfo
  {author} {\bibfnamefont {F.}~\bibnamefont {Bossi}}, \bibinfo {author}
  {\bibfnamefont {P.}~\bibnamefont {Ciambrone}}, \bibinfo {author}
  {\bibfnamefont {A.}~\bibnamefont {D’Elia}}, \bibinfo {author}
  {\bibfnamefont {D.}~\bibnamefont {Di~Gioacchino}}, \bibinfo {author}
  {\bibfnamefont {G.}~\bibnamefont {Di~Pirro}}, \bibinfo {author}
  {\bibfnamefont {B.}~\bibnamefont {D{\"o}brich}}, \bibinfo {author}
  {\bibfnamefont {P.}~\bibnamefont {Falferi}}, \emph {et~al.},\ }\href
  {https://doi.org/10.1016/j.dark.2023.101370} {\bibfield  {journal} {\bibinfo
  {journal} {Physics of the Dark Universe}\ }\textbf {\bibinfo {volume} {42}},\
  \bibinfo {pages} {101370} (\bibinfo {year} {2023})}\BibitemShut {NoStop}%
\bibitem [{\citenamefont {De~Miguel}\ \emph {et~al.}(2026)\citenamefont
  {De~Miguel}, \citenamefont {Joven}, \citenamefont {Hern{\'a}ndez-Su{\'a}rez},
  \citenamefont {Hern{\'a}ndez-Cabrera}, \citenamefont {Lorenzo-Hern{\'a}ndez},
  \citenamefont {Carroll}, \citenamefont {Hoyland}, \citenamefont {Carlin},
  \citenamefont {Gardikiotis}, \citenamefont {Kryemadhi} \emph
  {et~al.}}]{de2026first}%
  \BibitemOpen
  \bibfield  {author} {\bibinfo {author} {\bibfnamefont {J.}~\bibnamefont
  {De~Miguel}}, \bibinfo {author} {\bibfnamefont {E.}~\bibnamefont {Joven}},
  \bibinfo {author} {\bibfnamefont {E.}~\bibnamefont
  {Hern{\'a}ndez-Su{\'a}rez}}, \bibinfo {author} {\bibfnamefont {J.~F.}\
  \bibnamefont {Hern{\'a}ndez-Cabrera}}, \bibinfo {author} {\bibfnamefont
  {H.}~\bibnamefont {Lorenzo-Hern{\'a}ndez}}, \bibinfo {author} {\bibfnamefont
  {D.}~\bibnamefont {Carroll}}, \bibinfo {author} {\bibfnamefont {R.~J.}\
  \bibnamefont {Hoyland}}, \bibinfo {author} {\bibfnamefont {E.~S.}\
  \bibnamefont {Carlin}}, \bibinfo {author} {\bibfnamefont {A.}~\bibnamefont
  {Gardikiotis}}, \bibinfo {author} {\bibfnamefont {A.}~\bibnamefont
  {Kryemadhi}}, \emph {et~al.},\ }\href {https://doi.org/10.1103/q5yq-jj9m}
  {\bibfield  {journal} {\bibinfo  {journal} {Physical Review D}\ }\textbf
  {\bibinfo {volume} {114}},\ \bibinfo {pages} {063047} (\bibinfo {year}
  {2026})}\BibitemShut {NoStop}%
\bibitem [{\citenamefont {Crisosto}\ \emph {et~al.}(2020)\citenamefont
  {Crisosto}, \citenamefont {Sikivie}, \citenamefont {Sullivan}, \citenamefont
  {Tanner}, \citenamefont {Yang},\ and\ \citenamefont
  {Rybka}}]{crisosto2020admx}%
  \BibitemOpen
  \bibfield  {author} {\bibinfo {author} {\bibfnamefont {N.}~\bibnamefont
  {Crisosto}}, \bibinfo {author} {\bibfnamefont {P.}~\bibnamefont {Sikivie}},
  \bibinfo {author} {\bibfnamefont {N.}~\bibnamefont {Sullivan}}, \bibinfo
  {author} {\bibfnamefont {D.}~\bibnamefont {Tanner}}, \bibinfo {author}
  {\bibfnamefont {J.}~\bibnamefont {Yang}},\ and\ \bibinfo {author}
  {\bibfnamefont {G.}~\bibnamefont {Rybka}},\ }\href
  {https://doi.org/10.1103/PhysRevLett.124.241101} {\bibfield  {journal}
  {\bibinfo  {journal} {Physical Review Letters}\ }\textbf {\bibinfo {volume}
  {124}},\ \bibinfo {pages} {241101} (\bibinfo {year} {2020})}\BibitemShut
  {NoStop}%
\bibitem [{\citenamefont {Quiskamp}\ \emph {et~al.}(2025)\citenamefont
  {Quiskamp}, \citenamefont {Flower}, \citenamefont {Samuels}, \citenamefont
  {McAllister}, \citenamefont {Altin}, \citenamefont {Ivanov}, \citenamefont
  {Goryachev},\ and\ \citenamefont {Tobar}}]{quiskamp2025near}%
  \BibitemOpen
  \bibfield  {author} {\bibinfo {author} {\bibfnamefont {A.~P.}\ \bibnamefont
  {Quiskamp}}, \bibinfo {author} {\bibfnamefont {G.~R.}\ \bibnamefont
  {Flower}}, \bibinfo {author} {\bibfnamefont {S.}~\bibnamefont {Samuels}},
  \bibinfo {author} {\bibfnamefont {B.~T.}\ \bibnamefont {McAllister}},
  \bibinfo {author} {\bibfnamefont {P.}~\bibnamefont {Altin}}, \bibinfo
  {author} {\bibfnamefont {E.~N.}\ \bibnamefont {Ivanov}}, \bibinfo {author}
  {\bibfnamefont {M.}~\bibnamefont {Goryachev}},\ and\ \bibinfo {author}
  {\bibfnamefont {M.~E.}\ \bibnamefont {Tobar}},\ }\href
  {https://doi.org/10.1103/PhysRevD.111.095007} {\bibfield  {journal} {\bibinfo
   {journal} {Physical Review D}\ }\textbf {\bibinfo {volume} {111}},\ \bibinfo
  {pages} {095007} (\bibinfo {year} {2025})}\BibitemShut {NoStop}%
\bibitem [{\citenamefont {Quiskamp}\ \emph {et~al.}(2024)\citenamefont
  {Quiskamp}, \citenamefont {McAllister}, \citenamefont {Altin}, \citenamefont
  {Ivanov}, \citenamefont {Goryachev},\ and\ \citenamefont {Tobar}}]{ORGANCog}%
  \BibitemOpen
  \bibfield  {author} {\bibinfo {author} {\bibfnamefont {A.}~\bibnamefont
  {Quiskamp}}, \bibinfo {author} {\bibfnamefont {B.~T.}\ \bibnamefont
  {McAllister}}, \bibinfo {author} {\bibfnamefont {P.}~\bibnamefont {Altin}},
  \bibinfo {author} {\bibfnamefont {E.~N.}\ \bibnamefont {Ivanov}}, \bibinfo
  {author} {\bibfnamefont {M.}~\bibnamefont {Goryachev}},\ and\ \bibinfo
  {author} {\bibfnamefont {M.~E.}\ \bibnamefont {Tobar}},\ }\href
  {https://doi.org/10.1103/PhysRevLett.132.031601} {\bibfield  {journal}
  {\bibinfo  {journal} {Phys. Rev. Lett.}\ }\textbf {\bibinfo {volume} {132}},\
  \bibinfo {pages} {031601} (\bibinfo {year} {2024})}\BibitemShut {NoStop}%
\bibitem [{\citenamefont {Amaral}\ \emph {et~al.}(2026)\citenamefont {Amaral},
  \citenamefont {Blas}, \citenamefont {Borysenkova}, \citenamefont {Budker},
  \citenamefont {D'Elia}, \citenamefont {Dho}, \citenamefont
  {D{\'\i}az-Morcillo}, \citenamefont {Di~Gioacchino}, \citenamefont {Ellis},
  \citenamefont {Gatti} \emph {et~al.}}]{amaral2026global}%
  \BibitemOpen
  \bibfield  {author} {\bibinfo {author} {\bibfnamefont {D.}~\bibnamefont
  {Amaral}}, \bibinfo {author} {\bibfnamefont {D.}~\bibnamefont {Blas}},
  \bibinfo {author} {\bibfnamefont {Y.}~\bibnamefont {Borysenkova}}, \bibinfo
  {author} {\bibfnamefont {D.}~\bibnamefont {Budker}}, \bibinfo {author}
  {\bibfnamefont {A.}~\bibnamefont {D'Elia}}, \bibinfo {author} {\bibfnamefont
  {G.}~\bibnamefont {Dho}}, \bibinfo {author} {\bibfnamefont {A.}~\bibnamefont
  {D{\'\i}az-Morcillo}}, \bibinfo {author} {\bibfnamefont {D.}~\bibnamefont
  {Di~Gioacchino}}, \bibinfo {author} {\bibfnamefont {S.}~\bibnamefont
  {Ellis}}, \bibinfo {author} {\bibfnamefont {C.}~\bibnamefont {Gatti}}, \emph
  {et~al.},\ }\href {https://doi.org/10.1103/y1bf-4rfn} {\bibfield  {journal}
  {\bibinfo  {journal} {Physical Review D}\ }\textbf {\bibinfo {volume}
  {114}},\ \bibinfo {pages} {092011} (\bibinfo {year} {2026})},\ \Eprint
  {https://arxiv.org/abs/2603.24645} {arXiv:2603.24645} \BibitemShut {NoStop}%
\bibitem [{\citenamefont {Domcke}\ and\ \citenamefont
  {Bloch}(2026)}]{domcke2026halbach}%
  \BibitemOpen
  \bibfield  {author} {\bibinfo {author} {\bibfnamefont {V.}~\bibnamefont
  {Domcke}}\ and\ \bibinfo {author} {\bibfnamefont {I.~M.}\ \bibnamefont
  {Bloch}},\ }\href@noop {} {\bibinfo {title} {Halbach magnetic weber bars}},\
  \bibinfo {howpublished} {arXiv:2607.29388} (\bibinfo {year} {2026}),\ \Eprint
  {https://arxiv.org/abs/2607.29388} {arXiv:2607.29388} \BibitemShut {NoStop}%
\bibitem [{\citenamefont {Ankel}\ \emph {et~al.}(2026)\citenamefont {Ankel},
  \citenamefont {Bartram}, \citenamefont {Begin}, \citenamefont {Bell},
  \citenamefont {Chaudhuri}, \citenamefont {Cho}, \citenamefont {Corbin},
  \citenamefont {Craddock}, \citenamefont {Cuadra}, \citenamefont {Droster}
  \emph {et~al.}}]{ankel2026dmradio}%
  \BibitemOpen
  \bibfield  {author} {\bibinfo {author} {\bibfnamefont {V.}~\bibnamefont
  {Ankel}}, \bibinfo {author} {\bibfnamefont {C.}~\bibnamefont {Bartram}},
  \bibinfo {author} {\bibfnamefont {J.}~\bibnamefont {Begin}}, \bibinfo
  {author} {\bibfnamefont {C.}~\bibnamefont {Bell}}, \bibinfo {author}
  {\bibfnamefont {S.}~\bibnamefont {Chaudhuri}}, \bibinfo {author}
  {\bibfnamefont {H.-M.}\ \bibnamefont {Cho}}, \bibinfo {author} {\bibfnamefont
  {J.}~\bibnamefont {Corbin}}, \bibinfo {author} {\bibfnamefont
  {W.}~\bibnamefont {Craddock}}, \bibinfo {author} {\bibfnamefont
  {S.}~\bibnamefont {Cuadra}}, \bibinfo {author} {\bibfnamefont
  {A.}~\bibnamefont {Droster}}, \emph {et~al.},\ }\href
  {https://doi.org/10.1103/rwv6-8hr3} {\bibfield  {journal} {\bibinfo
  {journal} {Physical Review D}\ }\textbf {\bibinfo {volume} {114}},\ \bibinfo
  {pages} {092004} (\bibinfo {year} {2026})}\BibitemShut {NoStop}%
\bibitem [{\citenamefont {Ouellet}\ \emph {et~al.}(2019)\citenamefont
  {Ouellet}, \citenamefont {Salemi}, \citenamefont {Foster}, \citenamefont
  {Henning}, \citenamefont {Bogorad}, \citenamefont {Conrad}, \citenamefont
  {Formaggio}, \citenamefont {Kahn}, \citenamefont {Minervini}, \citenamefont
  {Radovinsky} \emph {et~al.}}]{ouellet2019first}%
  \BibitemOpen
  \bibfield  {author} {\bibinfo {author} {\bibfnamefont {J.~L.}\ \bibnamefont
  {Ouellet}}, \bibinfo {author} {\bibfnamefont {C.~P.}\ \bibnamefont {Salemi}},
  \bibinfo {author} {\bibfnamefont {J.~W.}\ \bibnamefont {Foster}}, \bibinfo
  {author} {\bibfnamefont {R.}~\bibnamefont {Henning}}, \bibinfo {author}
  {\bibfnamefont {Z.}~\bibnamefont {Bogorad}}, \bibinfo {author} {\bibfnamefont
  {J.~M.}\ \bibnamefont {Conrad}}, \bibinfo {author} {\bibfnamefont {J.~A.}\
  \bibnamefont {Formaggio}}, \bibinfo {author} {\bibfnamefont {Y.}~\bibnamefont
  {Kahn}}, \bibinfo {author} {\bibfnamefont {J.}~\bibnamefont {Minervini}},
  \bibinfo {author} {\bibfnamefont {A.}~\bibnamefont {Radovinsky}}, \emph
  {et~al.},\ }\href {https://doi.org/10.1103/PhysRevLett.122.121802} {\bibfield
   {journal} {\bibinfo  {journal} {Physical review letters}\ }\textbf {\bibinfo
  {volume} {122}},\ \bibinfo {pages} {121802} (\bibinfo {year}
  {2019})}\BibitemShut {NoStop}%
\bibitem [{\citenamefont {Zhang}\ \emph {et~al.}(2022)\citenamefont {Zhang},
  \citenamefont {Horns},\ and\ \citenamefont {Ghosh}}]{zhang2022search}%
  \BibitemOpen
  \bibfield  {author} {\bibinfo {author} {\bibfnamefont {Z.}~\bibnamefont
  {Zhang}}, \bibinfo {author} {\bibfnamefont {D.}~\bibnamefont {Horns}},\ and\
  \bibinfo {author} {\bibfnamefont {O.}~\bibnamefont {Ghosh}},\ }\href
  {https://doi.org/10.1103/PhysRevD.106.023003} {\bibfield  {journal} {\bibinfo
   {journal} {Physical Review D}\ }\textbf {\bibinfo {volume} {106}},\ \bibinfo
  {pages} {023003} (\bibinfo {year} {2022})}\BibitemShut {NoStop}%
\bibitem [{\citenamefont {Devlin}\ \emph {et~al.}(2021)\citenamefont {Devlin},
  \citenamefont {Borchert}, \citenamefont {Erlewein}, \citenamefont {Fleck},
  \citenamefont {Harrington}, \citenamefont {Latacz}, \citenamefont {Warncke},
  \citenamefont {Wursten}, \citenamefont {Bohman}, \citenamefont {Mooser} \emph
  {et~al.}}]{devlin2021constraints}%
  \BibitemOpen
  \bibfield  {author} {\bibinfo {author} {\bibfnamefont {J.~A.}\ \bibnamefont
  {Devlin}}, \bibinfo {author} {\bibfnamefont {M.~J.}\ \bibnamefont
  {Borchert}}, \bibinfo {author} {\bibfnamefont {S.}~\bibnamefont {Erlewein}},
  \bibinfo {author} {\bibfnamefont {M.}~\bibnamefont {Fleck}}, \bibinfo
  {author} {\bibfnamefont {J.~A.}\ \bibnamefont {Harrington}}, \bibinfo
  {author} {\bibfnamefont {B.}~\bibnamefont {Latacz}}, \bibinfo {author}
  {\bibfnamefont {J.}~\bibnamefont {Warncke}}, \bibinfo {author} {\bibfnamefont
  {E.}~\bibnamefont {Wursten}}, \bibinfo {author} {\bibfnamefont {M.~A.}\
  \bibnamefont {Bohman}}, \bibinfo {author} {\bibfnamefont {A.~H.}\
  \bibnamefont {Mooser}}, \emph {et~al.},\ }\href
  {https://doi.org/10.1103/PhysRevLett.126.041301} {\bibfield  {journal}
  {\bibinfo  {journal} {Physical review letters}\ }\textbf {\bibinfo {volume}
  {126}},\ \bibinfo {pages} {041301} (\bibinfo {year} {2021})}\BibitemShut
  {NoStop}%
\bibitem [{\citenamefont {Budker}\ \emph {et~al.}(2014)\citenamefont {Budker},
  \citenamefont {Graham}, \citenamefont {Ledbetter}, \citenamefont
  {Rajendran},\ and\ \citenamefont {Sushkov}}]{budker2014proposal}%
  \BibitemOpen
  \bibfield  {author} {\bibinfo {author} {\bibfnamefont {D.}~\bibnamefont
  {Budker}}, \bibinfo {author} {\bibfnamefont {P.~W.}\ \bibnamefont {Graham}},
  \bibinfo {author} {\bibfnamefont {M.}~\bibnamefont {Ledbetter}}, \bibinfo
  {author} {\bibfnamefont {S.}~\bibnamefont {Rajendran}},\ and\ \bibinfo
  {author} {\bibfnamefont {A.~O.}\ \bibnamefont {Sushkov}},\ }\href
  {https://doi.org/10.1103/PhysRevX.4.021030} {\bibfield  {journal} {\bibinfo
  {journal} {Physical Review X}\ }\textbf {\bibinfo {volume} {4}},\ \bibinfo
  {pages} {021030} (\bibinfo {year} {2014})}\BibitemShut {NoStop}%
\bibitem [{\citenamefont {Ahn}\ \emph {et~al.}(2026)\citenamefont {Ahn},
  \citenamefont {Braggio}, \citenamefont {Carugno}, \citenamefont {D'Agostino},
  \citenamefont {Di~Vora}, \citenamefont {Falferi}, \citenamefont {Ortolan},
  \citenamefont {Ruoso},\ and\ \citenamefont
  {Ruggiero}}]{ahn2026superconducting}%
  \BibitemOpen
  \bibfield  {author} {\bibinfo {author} {\bibfnamefont {D.}~\bibnamefont
  {Ahn}}, \bibinfo {author} {\bibfnamefont {C.}~\bibnamefont {Braggio}},
  \bibinfo {author} {\bibfnamefont {G.}~\bibnamefont {Carugno}}, \bibinfo
  {author} {\bibfnamefont {D.}~\bibnamefont {D'Agostino}}, \bibinfo {author}
  {\bibfnamefont {R.}~\bibnamefont {Di~Vora}}, \bibinfo {author} {\bibfnamefont
  {P.}~\bibnamefont {Falferi}}, \bibinfo {author} {\bibfnamefont
  {A.}~\bibnamefont {Ortolan}}, \bibinfo {author} {\bibfnamefont
  {G.}~\bibnamefont {Ruoso}},\ and\ \bibinfo {author} {\bibfnamefont
  {M.}~\bibnamefont {Ruggiero}},\ }\href@noop {} {\bibinfo {title} {A
  superconducting lc resonator in a multi-tesla magnetic field for tabletop khz
  gravitational-wave detection}},\ \bibinfo {howpublished} {arXiv:2610.31430}
  (\bibinfo {year} {2026}),\ \Eprint {https://arxiv.org/abs/2610.31430}
  {arXiv:2610.31430} \BibitemShut {NoStop}%
\bibitem [{\citenamefont {Bub}\ \emph {et~al.}(2023)\citenamefont {Bub},
  \citenamefont {Chen}, \citenamefont {Du}, \citenamefont {Li}, \citenamefont
  {Zhang},\ and\ \citenamefont {Zurek}}]{bub2023quantum}%
  \BibitemOpen
  \bibfield  {author} {\bibinfo {author} {\bibfnamefont {M.~W.}\ \bibnamefont
  {Bub}}, \bibinfo {author} {\bibfnamefont {Y.}~\bibnamefont {Chen}}, \bibinfo
  {author} {\bibfnamefont {Y.}~\bibnamefont {Du}}, \bibinfo {author}
  {\bibfnamefont {D.}~\bibnamefont {Li}}, \bibinfo {author} {\bibfnamefont
  {Y.}~\bibnamefont {Zhang}},\ and\ \bibinfo {author} {\bibfnamefont {K.~M.}\
  \bibnamefont {Zurek}},\ }\href {https://doi.org/10.1103/PhysRevD.108.064038}
  {\bibfield  {journal} {\bibinfo  {journal} {Physical Review D}\ }\textbf
  {\bibinfo {volume} {108}},\ \bibinfo {pages} {064038} (\bibinfo {year}
  {2023})}\BibitemShut {NoStop}%
\bibitem [{\citenamefont {Schnabel}\ and\ \citenamefont
  {Korobko}(2025)}]{schnabel2025optical}%
  \BibitemOpen
  \bibfield  {author} {\bibinfo {author} {\bibfnamefont {R.}~\bibnamefont
  {Schnabel}}\ and\ \bibinfo {author} {\bibfnamefont {M.}~\bibnamefont
  {Korobko}},\ }\href {https://doi.org/10.1038/s41598-025-08668-x} {\bibfield
  {journal} {\bibinfo  {journal} {Scientific Reports}\ }\textbf {\bibinfo
  {volume} {15}},\ \bibinfo {pages} {25733} (\bibinfo {year}
  {2025})}\BibitemShut {NoStop}%
\bibitem [{\citenamefont {Chou}\ \emph {et~al.}(2017)\citenamefont {Chou},
  \citenamefont {Gustafson}, \citenamefont {Hogan}, \citenamefont {Kamai},
  \citenamefont {Kwon}, \citenamefont {Lanza}, \citenamefont {Larson},
  \citenamefont {McCuller}, \citenamefont {Meyer}, \citenamefont {Richardson}
  \emph {et~al.}}]{chou2017mhz}%
  \BibitemOpen
  \bibfield  {author} {\bibinfo {author} {\bibfnamefont {A.~S.}\ \bibnamefont
  {Chou}}, \bibinfo {author} {\bibfnamefont {R.}~\bibnamefont {Gustafson}},
  \bibinfo {author} {\bibfnamefont {C.}~\bibnamefont {Hogan}}, \bibinfo
  {author} {\bibfnamefont {B.}~\bibnamefont {Kamai}}, \bibinfo {author}
  {\bibfnamefont {O.}~\bibnamefont {Kwon}}, \bibinfo {author} {\bibfnamefont
  {R.}~\bibnamefont {Lanza}}, \bibinfo {author} {\bibfnamefont {S.~L.}\
  \bibnamefont {Larson}}, \bibinfo {author} {\bibfnamefont {L.}~\bibnamefont
  {McCuller}}, \bibinfo {author} {\bibfnamefont {S.~S.}\ \bibnamefont {Meyer}},
  \bibinfo {author} {\bibfnamefont {J.}~\bibnamefont {Richardson}}, \emph
  {et~al.},\ }\href {https://doi.org/10.1103/physrevd.95.063002} {\bibfield
  {journal} {\bibinfo  {journal} {Physical Review D}\ }\textbf {\bibinfo
  {volume} {95}},\ \bibinfo {pages} {063002} (\bibinfo {year}
  {2017})}\BibitemShut {NoStop}%
\bibitem [{\citenamefont {Nadji}\ \emph {et~al.}(2025)\citenamefont {Nadji},
  \citenamefont {Wittel}, \citenamefont {Mukund}, \citenamefont {Lough},
  \citenamefont {Affeldt}, \citenamefont {Bergamin}, \citenamefont {Brinkmann},
  \citenamefont {Kringel}, \citenamefont {L{\"u}ck}, \citenamefont {Weinert}
  \emph {et~al.}}]{nadji2025geo}%
  \BibitemOpen
  \bibfield  {author} {\bibinfo {author} {\bibfnamefont {S.}~\bibnamefont
  {Nadji}}, \bibinfo {author} {\bibfnamefont {H.}~\bibnamefont {Wittel}},
  \bibinfo {author} {\bibfnamefont {N.}~\bibnamefont {Mukund}}, \bibinfo
  {author} {\bibfnamefont {J.}~\bibnamefont {Lough}}, \bibinfo {author}
  {\bibfnamefont {C.}~\bibnamefont {Affeldt}}, \bibinfo {author} {\bibfnamefont
  {F.}~\bibnamefont {Bergamin}}, \bibinfo {author} {\bibfnamefont
  {M.}~\bibnamefont {Brinkmann}}, \bibinfo {author} {\bibfnamefont
  {V.}~\bibnamefont {Kringel}}, \bibinfo {author} {\bibfnamefont
  {H.}~\bibnamefont {L{\"u}ck}}, \bibinfo {author} {\bibfnamefont
  {M.}~\bibnamefont {Weinert}}, \emph {et~al.},\ }\href
  {https://doi.org/10.1088/1361-6382/ad9b69} {\bibfield  {journal} {\bibinfo
  {journal} {Classical and Quantum Gravity}\ }\textbf {\bibinfo {volume}
  {42}},\ \bibinfo {pages} {025009} (\bibinfo {year} {2025})}\BibitemShut
  {NoStop}%
\bibitem [{\citenamefont {Vermeulen}\ \emph {et~al.}(2021)\citenamefont
  {Vermeulen}, \citenamefont {Aiello}, \citenamefont {Ejlli}, \citenamefont
  {Griffiths}, \citenamefont {James}, \citenamefont {Dooley},\ and\
  \citenamefont {Grote}}]{vermeulen2021experiment}%
  \BibitemOpen
  \bibfield  {author} {\bibinfo {author} {\bibfnamefont {S.~M.}\ \bibnamefont
  {Vermeulen}}, \bibinfo {author} {\bibfnamefont {L.}~\bibnamefont {Aiello}},
  \bibinfo {author} {\bibfnamefont {A.}~\bibnamefont {Ejlli}}, \bibinfo
  {author} {\bibfnamefont {W.~L.}\ \bibnamefont {Griffiths}}, \bibinfo {author}
  {\bibfnamefont {A.~L.}\ \bibnamefont {James}}, \bibinfo {author}
  {\bibfnamefont {K.~L.}\ \bibnamefont {Dooley}},\ and\ \bibinfo {author}
  {\bibfnamefont {H.}~\bibnamefont {Grote}},\ }\href
  {https://doi.org/10.1088/1361-6382/abe757} {\bibfield  {journal} {\bibinfo
  {journal} {Classical and Quantum Gravity}\ }\textbf {\bibinfo {volume}
  {38}},\ \bibinfo {pages} {085008} (\bibinfo {year} {2021})}\BibitemShut
  {NoStop}%
\bibitem [{\citenamefont {Patra}\ \emph {et~al.}(2025)\citenamefont {Patra},
  \citenamefont {Aiello}, \citenamefont {Ejlli}, \citenamefont {Griffiths},
  \citenamefont {James}, \citenamefont {Kuntimaddi}, \citenamefont {Kwon},
  \citenamefont {Schwartz}, \citenamefont {Vahlbruch}, \citenamefont
  {Vermeulen} \emph {et~al.}}]{patra2025broadband}%
  \BibitemOpen
  \bibfield  {author} {\bibinfo {author} {\bibfnamefont {A.}~\bibnamefont
  {Patra}}, \bibinfo {author} {\bibfnamefont {L.}~\bibnamefont {Aiello}},
  \bibinfo {author} {\bibfnamefont {A.}~\bibnamefont {Ejlli}}, \bibinfo
  {author} {\bibfnamefont {W.~L.}\ \bibnamefont {Griffiths}}, \bibinfo {author}
  {\bibfnamefont {A.~L.}\ \bibnamefont {James}}, \bibinfo {author}
  {\bibfnamefont {N.}~\bibnamefont {Kuntimaddi}}, \bibinfo {author}
  {\bibfnamefont {O.}~\bibnamefont {Kwon}}, \bibinfo {author} {\bibfnamefont
  {E.}~\bibnamefont {Schwartz}}, \bibinfo {author} {\bibfnamefont
  {H.}~\bibnamefont {Vahlbruch}}, \bibinfo {author} {\bibfnamefont {S.~M.}\
  \bibnamefont {Vermeulen}}, \emph {et~al.},\ }\href
  {https://doi.org/10.1103/61j9-cjkk} {\bibfield  {journal} {\bibinfo
  {journal} {Physical review letters}\ }\textbf {\bibinfo {volume} {135}},\
  \bibinfo {pages} {101402} (\bibinfo {year} {2025})}\BibitemShut {NoStop}%
\bibitem [{\citenamefont {Domcke}\ \emph {et~al.}(2024)\citenamefont {Domcke},
  \citenamefont {Garcia-Cely}, \citenamefont {Lee},\ and\ \citenamefont
  {Rodd}}]{domcke2024symmetries}%
  \BibitemOpen
  \bibfield  {author} {\bibinfo {author} {\bibfnamefont {V.}~\bibnamefont
  {Domcke}}, \bibinfo {author} {\bibfnamefont {C.}~\bibnamefont {Garcia-Cely}},
  \bibinfo {author} {\bibfnamefont {S.~M.}\ \bibnamefont {Lee}},\ and\ \bibinfo
  {author} {\bibfnamefont {N.~L.}\ \bibnamefont {Rodd}},\ }\href
  {https://doi.org/10.1007/JHEP03(2024)128} {\bibfield  {journal} {\bibinfo
  {journal} {Journal of High Energy Physics}\ }\textbf {\bibinfo {volume}
  {2024}},\ \bibinfo {pages} {128} (\bibinfo {year} {2024})}\BibitemShut
  {NoStop}%
\bibitem [{\citenamefont {Schelkunoff}(1934)}]{schelkunoff1934theory}%
  \BibitemOpen
  \bibfield  {author} {\bibinfo {author} {\bibfnamefont {S.~A.}\ \bibnamefont
  {Schelkunoff}},\ }\href {https://doi.org/10.1002/j.1538-7305.1934.tb00679.x}
  {\bibfield  {journal} {\bibinfo  {journal} {Bell System Technical Journal}\
  }\textbf {\bibinfo {volume} {13}},\ \bibinfo {pages} {532} (\bibinfo {year}
  {1934})}\BibitemShut {NoStop}%
\bibitem [{\citenamefont {Vujevi{\'c}}\ \emph {et~al.}(2014)\citenamefont
  {Vujevi{\'c}}, \citenamefont {Modri{\'c}},\ and\ \citenamefont
  {Vuki{\'c}}}]{vujevic2014internal}%
  \BibitemOpen
  \bibfield  {author} {\bibinfo {author} {\bibfnamefont {S.}~\bibnamefont
  {Vujevi{\'c}}}, \bibinfo {author} {\bibfnamefont {T.}~\bibnamefont
  {Modri{\'c}}},\ and\ \bibinfo {author} {\bibfnamefont {B.}~\bibnamefont
  {Vuki{\'c}}},\ }\href
  {https://www.praiseworthyprize.org/jsm/index.php?journal=iree&op=view&page=article&path%5B%5D=14567}
  {\bibfield  {journal} {\bibinfo  {journal} {International Review of
  Electrical Engineering}\ }\textbf {\bibinfo {volume} {9}},\ \bibinfo {pages}
  {235} (\bibinfo {year} {2014})}\BibitemShut {NoStop}%
\bibitem [{\citenamefont {Ahn}\ \emph {et~al.}(2017)\citenamefont {Ahn},
  \citenamefont {Youn}, \citenamefont {Yoo}, \citenamefont {Kim}, \citenamefont
  {Jeong}, \citenamefont {Ahn}, \citenamefont {Kim}, \citenamefont {Lee},
  \citenamefont {Lee}, \citenamefont {Seong},\ and\ \citenamefont
  {Semertzidis}}]{ahn2017magnetoresistance}%
  \BibitemOpen
  \bibfield  {author} {\bibinfo {author} {\bibfnamefont {S.}~\bibnamefont
  {Ahn}}, \bibinfo {author} {\bibfnamefont {S.~W.}\ \bibnamefont {Youn}},
  \bibinfo {author} {\bibfnamefont {J.}~\bibnamefont {Yoo}}, \bibinfo {author}
  {\bibfnamefont {D.~L.}\ \bibnamefont {Kim}}, \bibinfo {author} {\bibfnamefont
  {J.}~\bibnamefont {Jeong}}, \bibinfo {author} {\bibfnamefont
  {M.}~\bibnamefont {Ahn}}, \bibinfo {author} {\bibfnamefont {J.}~\bibnamefont
  {Kim}}, \bibinfo {author} {\bibfnamefont {D.}~\bibnamefont {Lee}}, \bibinfo
  {author} {\bibfnamefont {J.}~\bibnamefont {Lee}}, \bibinfo {author}
  {\bibfnamefont {T.}~\bibnamefont {Seong}},\ and\ \bibinfo {author}
  {\bibfnamefont {Y.~K.}\ \bibnamefont {Semertzidis}},\ }\href
  {https://doi.org/10.1088/1748-0221/12/10/P10023} {\bibfield  {journal}
  {\bibinfo  {journal} {Journal of Instrumentation}\ }\textbf {\bibinfo
  {volume} {12}}\bibfield  {number} {\bibinfo  {number} { (10)},\ \bibinfo
  {pages} {P10023}},\ }\Eprint {https://arxiv.org/abs/1705.04754}
  {arXiv:1705.04754} \BibitemShut {NoStop}%
\bibitem [{\citenamefont {Calatroni}\ \emph {et~al.}(2019)\citenamefont
  {Calatroni}, \citenamefont {Arzeo}, \citenamefont {Aull}, \citenamefont
  {Himmerlich}, \citenamefont {Costa~Pinto}, \citenamefont {Vollenberg},
  \citenamefont {Di~Girolamo}, \citenamefont {Cruikshank}, \citenamefont
  {Chiggiato}, \citenamefont {Bajek}, \citenamefont {Wackerow},\ and\
  \citenamefont {Abdolvand}}]{calatroni2019cryogenic}%
  \BibitemOpen
  \bibfield  {author} {\bibinfo {author} {\bibfnamefont {S.}~\bibnamefont
  {Calatroni}}, \bibinfo {author} {\bibfnamefont {M.}~\bibnamefont {Arzeo}},
  \bibinfo {author} {\bibfnamefont {S.}~\bibnamefont {Aull}}, \bibinfo {author}
  {\bibfnamefont {M.}~\bibnamefont {Himmerlich}}, \bibinfo {author}
  {\bibfnamefont {P.}~\bibnamefont {Costa~Pinto}}, \bibinfo {author}
  {\bibfnamefont {W.}~\bibnamefont {Vollenberg}}, \bibinfo {author}
  {\bibfnamefont {B.}~\bibnamefont {Di~Girolamo}}, \bibinfo {author}
  {\bibfnamefont {P.}~\bibnamefont {Cruikshank}}, \bibinfo {author}
  {\bibfnamefont {P.}~\bibnamefont {Chiggiato}}, \bibinfo {author}
  {\bibfnamefont {D.}~\bibnamefont {Bajek}}, \bibinfo {author} {\bibfnamefont
  {S.}~\bibnamefont {Wackerow}},\ and\ \bibinfo {author} {\bibfnamefont
  {A.}~\bibnamefont {Abdolvand}},\ }\href
  {https://doi.org/10.1103/PhysRevAccelBeams.22.063101} {\bibfield  {journal}
  {\bibinfo  {journal} {Physical Review Accelerators and Beams}\ }\textbf
  {\bibinfo {volume} {22}},\ \bibinfo {pages} {063101} (\bibinfo {year}
  {2019})}\BibitemShut {NoStop}%
\bibitem [{\citenamefont {Faramarzi}\ \emph {et~al.}(2025)\citenamefont
  {Faramarzi}, \citenamefont {Sypkens}, \citenamefont {Stephenson},
  \citenamefont {Eom}, \citenamefont {LeDuc}, \citenamefont {Chaudhuri},\ and\
  \citenamefont {Day}}]{faramarzi2025near}%
  \BibitemOpen
  \bibfield  {author} {\bibinfo {author} {\bibfnamefont {F.}~\bibnamefont
  {Faramarzi}}, \bibinfo {author} {\bibfnamefont {S.}~\bibnamefont {Sypkens}},
  \bibinfo {author} {\bibfnamefont {R.}~\bibnamefont {Stephenson}}, \bibinfo
  {author} {\bibfnamefont {B.~H.}\ \bibnamefont {Eom}}, \bibinfo {author}
  {\bibfnamefont {H.}~\bibnamefont {LeDuc}}, \bibinfo {author} {\bibfnamefont
  {S.}~\bibnamefont {Chaudhuri}},\ and\ \bibinfo {author} {\bibfnamefont
  {P.}~\bibnamefont {Day}},\ }\href
  {https://doi.org/10.1103/PhysRevApplied.23.024063} {\bibfield  {journal}
  {\bibinfo  {journal} {Physical Review Applied}\ }\textbf {\bibinfo {volume}
  {23}},\ \bibinfo {pages} {024063} (\bibinfo {year} {2025})}\BibitemShut
  {NoStop}%
\bibitem [{\citenamefont {Ekin}(2006)}]{ekin2006experimental}%
  \BibitemOpen
  \bibfield  {author} {\bibinfo {author} {\bibfnamefont {J.~W.}\ \bibnamefont
  {Ekin}},\ }\href {https://doi.org/10.1093/acprof:oso/9780198570547.001.0001}
  {\emph {\bibinfo {title} {Experimental Techniques for Low-Temperature
  Measurements: Cryostat Design, Material Properties and Superconductor
  Critical-Current Testing}}}\ (\bibinfo  {publisher} {Oxford University
  Press},\ \bibinfo {address} {Oxford},\ \bibinfo {year} {2006})\ \bibinfo
  {note} {appendix A4.3}\BibitemShut {NoStop}%
\end{thebibliography}
\end{document}